\documentclass[a4paper]{article}
\usepackage{jheppub}
\usepackage{graphicx}
\usepackage{float}
\usepackage{placeins}
\usepackage{cancel}
\usepackage{tcolorbox}
\usepackage{soul}
\usepackage[dvipsnames]{xcolor}
\usepackage{enumitem}
\usepackage{bm}
\usepackage{amssymb}
\usepackage{booktabs}
\soulregister\eqref7

\hypersetup{
    colorlinks=true,
    linkcolor=NavyBlue,
    citecolor=NavyBlue,
    urlcolor=NavyBlue,
    pdftitle={From 1 to n: gluing local contour deformations for lattice correlation functions},
    pdfauthor={Gurtej Kanwar, Rajnandini Mukherjee},
    pdfpagemode=FullScreen,
    bookmarksopen=true,
}

\graphicspath{{./figs/}}

\newcommand{\obs}[0]{\mathcal{O}} 
\newcommand{\defobs}[0]{\mathcal{Q}} 
\newcommand{\tobs}[0]{\tilde{\mathcal{O}}} 
\newcommand{\pen}{e^{-2S_{\rm pen}}} 

\let\Re\undefined
\let\Im\undefined
\DeclareMathOperator{\Re}{Re}
\DeclareMathOperator{\Im}{Im}
\DeclarePairedDelimiter{\abs}{\lvert}{\rvert}

\DeclarePairedDelimiter{\ang}{\langle}{\rangle}

\DeclareMathOperator{\Var}{Var}
\DeclareMathOperator{\SNR}{SNR}
\newcommand{\var}[1]{\Var\left[#1\right]}

\title{From $1$ to $n$: gluing local contour deformations for lattice correlation functions}
\author[]{Gurtej Kanwar}
\author[]{and Rajnandini Mukherjee}
\affiliation[]{Higgs Centre of Theoretical Physics, School of Physics and Astronomy,\\
The University of Edinburgh, Edinburgh, UK}
\emailAdd{gkanwar@ed.ac.uk}
\emailAdd{r.mukherjee@ed.ac.uk}

\abstract{
Contour deformations of the path integral have demonstrated promising results for addressing sign and noise problems in lattice field theories.
This work introduces several practical developments for optimizing such contour deformations to minimize the variance of $n$-point correlation functions.
We show that at large separation the noise of an $n$-point function factorizes into contributions from each interpolating operator, reducing the task to learning an optimal deformation per operator, from which contours for any correlator geometry follow by gluing.
We then introduce a sequence of approximate objectives for optimizing the contour shape, leaving a single amplitude which is optimized using the full objective for only a few iterations.
The approach is tested in a complex scalar theory, the $XY$ model, and the $\mathbb{CP}^2$ model in one, two, and three dimensions, where we also report the scaling of the achievable variance reduction towards the continuum limit.
}

\begin{document}
\maketitle
\flushbottom
\clearpage

\section{Introduction}

Lattice field theory is a critical tool for studying strongly interacting field theories, such as Quantum Chromodynamics (QCD), candidate theories beyond the Standard Model, and statistical systems at or near criticality.
Since it is based fundamentally on Monte Carlo integration, however, statistical noise in measurements commonly limits the range of applications and results that are feasible.
The problem is particularly severe for $n$-point correlation functions, where the signal-to-noise ratio (SNR) generally degrades exponentially with the separation between observables.
As these correlation functions form the building blocks of most observables, a resolution to this issue would lead to significant improvements in almost all lattice field theory results.

A powerful physics-based perspective on the signal-to-noise problem in lattice correlation functions emerges by studying the variance itself as a physical correlation function~\cite{Parisi:1983ae,Lepage:1989hd}.
This idea can be understood by considering a generic two-point function,
\begin{equation}
    C(t) \equiv \left< \mathcal{O}_1(t) \mathcal{O}_2(0) \right>,
\end{equation}
written in terms of a separation $t$ along one axis, conventionally taken to be Euclidean time.
We assume here and below that the operators $\mathcal{O}_1$ and $\mathcal{O}_2$ are local functions of the sampled fields and have zero mean, either due to a symmetry or by subtraction.\footnote{This excludes correlation functions defined via Wick contractions in theories with dynamical fermions, which require a generalization of the methods explored here.}
A standard spectral decomposition argument implies that the asymptotic scaling of the correlation function is set by the spectrum accessed by the operators:
\begin{equation} \label{eq:corr-transfer}
    C(t) = \sum_n A_n e^{-E_n t} \quad \xrightarrow{t \gg 1/\Delta E} \quad A_0 \, e^{-E_0 t}.
\end{equation}
Here $n$ enumerates the eigenstates of the theory with associated energies $E_n$ and overlap factors $A_n \equiv \ang{0 | \mathcal{O}_1 | n} \ang{n | \mathcal{O}_2 | 0}$; $n = 0$ is the lowest-lying state with overlap onto the operators, and $\Delta E \equiv E_1 - E_0$ is the gap to the first excited state.
At large separations the variance approaches a positive, constant floor,
\begin{equation} \label{eq:var-scaling}
    \Var[C(t)] = \left< |\mathcal{O}_1(t)|^2 |\mathcal{O}_2(0)|^2 \right> - |C(t)|^2 \quad \xrightarrow{t \gg 1/\Delta E} \quad \left< |\mathcal{O}_1|^2 \right> \left< |\mathcal{O}_2|^2 \right>. 
\end{equation}
This constant floor arises because $|\mathcal{O}_1|^2$ and $|\mathcal{O}_2|^2$ carry vacuum quantum numbers, so the spectral decomposition of the variance is dominated by a zero-energy term, $E_0^{\rm var} = 0$.
Combining \eqref{eq:corr-transfer} and \eqref{eq:var-scaling} gives an SNR that degrades exponentially with the separation; for an estimate from $N_s$ independent samples,
\begin{equation}
    \SNR(t) \equiv \frac{|C(t)|}{\sqrt{\Var[C(t)] / N_s}} \quad \xrightarrow{t \gg 1/\Delta E} \quad \sqrt{N_s} e^{-E_0 t}.
\end{equation}
A similar argument applies to general $n$-point correlation functions.

This leads to the main motivating idea in this work: if the local operators $\mathcal{O}_1$ and $\mathcal{O}_2$ can be modified so that their fluctuations have smaller average magnitude, then the constant floor in \eqref{eq:var-scaling} is reduced, resolving a larger window of separations $t$ with $\SNR(t) \gtrsim 1$.
For any fixed floor, the signal-to-noise problem always reappears asymptotically, but gaining access to a sufficient window where excited-state effects are suppressed represents a practical breakthrough.
For local, unsmeared operators, the noise is driven by short-distance fluctuations, suggesting that local modifications of the estimators involved should be sufficient to solve this noise problem.
Crucially, the floor in \eqref{eq:var-scaling} factorizes into one factor per operator, so such modifications can be optimized for a single interpolating operator at a time, rather than globally for each separation and correlator arrangement.

In this work we study a method based on applying contour deformations to the path integral representation to define improved estimators of any given correlation function~\cite{Detmold:2020ncp,Detmold:2021ulb,Lin:2023svo,Kanwar:2023otc}.
This approach originates from the observation that the local fluctuations of operators---as well as their correlation functions---can be interpreted as a \emph{sign problem}, in that the central value is given by a strong cancellation between contributions with varying signs or complex phases~\cite{Wagman:2017gqi,Detmold:2018eqd}.
Path integral contour deformations have been applied to a variety of theories with extensive sign problems, in some cases significantly reducing or eliminating their effect~\cite{Cristoforetti:2012su,Cristoforetti:2013wha,Mukherjee:2013aga,Cristoforetti:2014gsa,Mukherjee:2014hsa,Aarts:2013fpa,Fujii:2015vha,Tanizaki:2015rda,Alexandru:2015xva,Alexandru:2015sua,Fukuma:2017fjq,Nishimura:2017vav,Mori:2017pne,Tanizaki:2017yow,Mori:2017nwj,Alexandru:2017oyw,Alexandru:2017czx,Ulybyshev:2017hbs,Valgushev:2018sqm,Alexandru:2018brw,Alexandru:2018ngw,Alexandru:2018fqp,Alexandru:2018ddf,Mou:2019gyl,Zambello:2019lva,DiRenzo:2020vou,Bharathkumar:2020kvz,Lawrence:2020irw,Wynen:2020uzx,DiRenzo:2020cgp,Pawlowski:2021bbu,Kanwar:2021tkd,Mishchenko:2021vnx,DiRenzo:2021kcw,Zambello:2021hso,Rodekamp:2022xpf,Lawrence:2022dba,Singh:2022diw,Gantgen:2023byf,Gantgen:2024nut,Hisayoshi:2025adi}, suggesting their applicability to the problem at hand.

A number of alternate approaches have also previously been considered for mitigating such noise problems.
A standard strategy is to smear the operators entering a correlation function, which similarly suppresses local fluctuations in each operator, lowering the floor in \eqref{eq:var-scaling}.
This however changes the physical meaning of the operators involved, potentially complicating renormalization or transfer-matrix interpretations of correlators.
Multihit and multilevel updates reduce noise by averaging local fluctuations before calculating the correlation function~\cite{Parisi:1983hm,Luscher:2001up,Meyer:2002cd,GarciaVera:2016dau,Ce:2016idq,Ce:2016ajy,Ce:2019yds,DallaBrida:2020cik,Altenkort:2021jbk,Giusti:2021qhk,Giusti:2022xdh,Barca:2024fpc,Singha:2025lsd,Barca:2025dca,Harris:2026ybd}.
This requires either modifying the sampling process or sampling more, often at substantial computational cost.
In contrast, the contour deformation method just redefines the observable estimator, with no additional sampling and no change to the physical meaning of the observables.
Finally, recent works have shown that it is feasible to construct flow-based control variates to reduce local fluctuations without changing operator definitions~\cite{Bacchio:2022vje,Abbott:2026ylv,Abbott:2026vui}.
While the aim is similar to the contour-deformation method, the optimization problem we study here has a qualitatively different structure, making it potentially complementary to the flow-based approach.

The primary aim of this work is to investigate how contour deformations can be used to reduce variance in correlation functions in a scalable and practical way.
Building on the factorization above, we learn a deformation for each interpolating operator and glue these together deterministically for each $n$-point function geometry to be studied.
We also introduce a series of approximations to the objective function used to optimize one-point deformations, and demonstrate over a wide range of examples that they remain accurate.
The result is an efficient, largely analytic route to the deformations, and in some cases predictions for the scaling of the SNR towards the continuum limit.

The remainder of this work is organized as follows.
Section~\ref{sec:methodology} introduces our methodology, including path integral deformations for observables, contour deformations obtained by gluing, and a series of approximations that simplify the optimization process.
Section~\ref{sec:theories} establishes the conventions for the three lattice field theories used here for numerical tests.
Section~\ref{sec:results} presents our main numerical results and observations.
Section~\ref{sec:conclusions} concludes and provides an outlook.

\section{Methodology}
\label{sec:methodology}
Throughout this section, we consider a generic observable $\ang{\obs}$ defined as the expectation value of $\obs$ in a lattice field theory path integral.
Denoting a general lattice field configuration by $\phi \in \mathcal{X}$, with $\mathcal{X}$ an appropriate ambient space defined below, the path integral is written as
\begin{equation}
    \ang{\obs} \equiv \frac{1}{\mathcal{Z}} \int_{\gamma} d[\phi] \, e^{-S(\phi)} \obs(\phi), \qquad \mathcal{Z} = \int_{\gamma} d[\phi] \, e^{-S(\phi)}.
\end{equation}
Note that, to start, the method must be formulated in \emph{real} integration variables.
In particular, we take the integration contour to be defined by a real parameterization of the field manifold in terms of a real $D$-dimensional chart, $\gamma \subseteq \mathcal{X} \subseteq \mathbb{R}^{D}$.
It is this chart that is complexified, and the deformed contour $\gamma'$ introduced below must lie within that complexification.
For each theory the deformation then acts on these real coordinates, giving each of them an imaginary part.
Fields that are themselves complex- or group-valued are therefore never complexified directly.

\subsection{Contour deformation}
In the cases of interest, we assume the integrand $\exp(-S(\phi)) \, \obs(\phi)$ admits an analytic continuation to a holomorphic function of the complexified field variables $\tilde{\phi} \in \mathcal{X}_{\mathbb{C}}$ on some domain $\mathcal{D} \subseteq \mathcal{X}_{\mathbb{C}} \subseteq \mathbb{C}^{D}$ containing $\gamma$.
When $\gamma$ is a non-trivial manifold, this continuation depends on the embedding space $\mathcal{X}$ and on how $\gamma$ is defined within it.
We fix such a choice for the non-trivial $\mathbb{CP}^{N}$ manifold in Section~\ref{sec:cpn}.

By Cauchy's theorem, the integral remains unchanged when evaluated on any \emph{deformed} contour $\gamma' \subseteq \mathcal{D}$ satisfying two conditions: (i) $\gamma'$ is reached from $\gamma$ by a continuous deformation within $\mathcal{D}$; for compact spaces, equivalently, the oriented union $\gamma' \cup \gamma^{-1}$ bounds a subdomain of $\mathcal{D}$.
(ii) If $\gamma$ and $\gamma'$ are non-compact, the integrand decays fast enough that the surface joining them at infinity contributes nothing.

In practice it is convenient to both specify and parameterize $\gamma'$ by a one-to-one map $\mathcal{F}: \gamma \to \gamma'$ which sends each $\phi \mapsto \tilde{\phi}$.
Mapping back to $\phi$ rewrites $\ang{\obs}$ as the average of a deformed observable $\defobs$ over the original measure,
\begin{equation} \label{eq:defobs}
  \ang{\obs} = \frac{1}{\mathcal{Z}} \int_{\gamma'} d[\tilde{\phi}] \, e^{-S(\tilde{\phi})} \obs(\tilde{\phi})
  = \frac{1}{\mathcal{Z}} \int_{\gamma} d[\phi] \, e^{-S(\phi)} \defobs(\phi) = \ang{\defobs},
\end{equation}
where
\begin{gather}
    \defobs \equiv \det [J(\phi)] \,e^{-\Delta S(\phi)}\,\tobs(\phi), \\
    J(\phi) = \frac{\partial \mathcal{F}(\phi)}{\partial \phi}, \quad \Delta S(\phi) = S(\mathcal{F}(\phi)) - S(\phi), \quad \tobs(\phi) = \obs(\mathcal{F}(\phi)).
\end{gather}
In contrast to the usual change-of-variables for real-valued integration, here the Jacobian determinant $\det[J]$ appears with no absolute value and is in general complex.
The final equality in \eqref{eq:defobs} shows that $\defobs$ is an unbiased estimator of $\ang{\obs}$, but its variance in general depends on the choice of contour (i.e., the choice of map $\mathcal{F}$).

The remainder of this work considers various ways to parameterize and optimize the map $\mathcal{F}$ such that the variance $\Var[\defobs]$ is minimized.
Expanding the variance gives
\begin{equation} \label{eq:varQ}
    \Var[\defobs] = \ang{\abs{\defobs}^2} - \abs{\ang{\defobs}}^2 = \ang{|\tobs|^2 e^{-2 S_{\rm pen}}} - \abs{\ang{\obs}}^2,
\end{equation}
where we have collected the change in action and the Jacobian factor into the \emph{penalty} action
\begin{equation} \label{eq:penalty-action}
    S_{\rm pen}(\phi) = \Re[\Delta S(\phi) - \log \det J(\phi)].
\end{equation}
Since $\ang{\defobs}$ is fixed by \eqref{eq:defobs}, minimizing the variance amounts to minimizing the second moment, which we take as the objective.
As argued in more detail below, $\abs{\tobs}^2$ `sources' a useful deformation near the operator, while $\pen$ `penalizes' deformations that are not smooth in space or in field space; the balance between the two sets the scale of the optimal deformation.

A deformation that reduces the variance also mitigates the associated sign problem: at fixed $\ang{\defobs}$, a smaller $\ang{\abs{\defobs}^2}$ means less cancellation between contributions of differing phase.
This suggests that a useful integration contour is one that covers a region of field space where the phase of the integrand is stationary or fluctuates weakly.
This condition is however not straightforward to impose as an objective for optimization, and in the following we minimize the variance directly.

\subsection{Gluing one-point deformations}
\label{sec:one-point}
Since the variance floor is a product of one factor per interpolating operator, we construct contour deformations for $n$-point functions by \emph{gluing together} optimized contours targeting the noise of each constituent operator.
Writing a general $n$-point function as
\begin{equation}
    \ang{\mathcal{O}_1 \mathcal{O}_2 \dots \mathcal{O}_n},
\end{equation}
the first objective is then to find deformed contours $\gamma'_1, \gamma'_2, \dots, \gamma'_n$ that lead to deformed observables $\defobs_i$, $i \in \{1, \dots, n\}$ with
\begin{equation}
    \ang{\defobs_i} = \ang{\obs_i}, \quad \Var[\defobs_i] \ll \Var[\obs_i]
\end{equation}
and the improved variance floor
\begin{equation}
    \ang{\abs{\defobs_1}^2} \dots \ang{\abs{\defobs_n}^2} \ll \ang{\abs{\obs_1}^2} \dots \ang{\abs{\obs_n}^2}.
\end{equation}
An optimal deformation would in effect \emph{solve} the relevant one-point functions such that $\Var[\defobs_i] = 0$, entirely removing the floor of the variance and improving the fundamental scaling.
Such a deformation would have to evade the standard transfer-matrix argument, and is therefore only possible if the deformed observables $\defobs_i$ depend on the field configuration over the whole lattice.
This is not unexpected, since the penalty term in \eqref{eq:varQ} requires any localized deformation to fall off smoothly.
In practice we instead fix a target variance floor at which the relevant $n$-point function is sufficiently resolved, which provides a concrete stopping criterion.

Gluing the one-point deformations $\gamma'_i$ into a deformation $\gamma'$ for the associated $n$-point function requires that they be mutually compatible. Locality naturally provides this compatibility.
In this work, we constrain each $\gamma'_i$ to only deform the field variables within a spatial neighborhood of the support of $\obs_i$, automatically ensuring that at large separations---the regime relevant to the signal-to-noise problem---the deformations can be consistently applied within each respective neighborhood.

In practice, it is still necessary to define the behavior of this gluing procedure when local regions overlap.
The deformations used in this work are all specified by a real field $F$ on the real coordinates $\phi$. On a flat chart this is a \emph{vertical deformation},
\begin{equation} \label{eq:vertical-deform}
    \tilde{\phi} = \phi + i F(\phi),
\end{equation}
while a constrained chart additionally fixes a real factor $\Lambda(F)$ multiplying $\phi$ to preserve the constraint. Either way $F$ alone specifies the contour.
Writing $F_1, \dots, F_n$ for the deformations associated to $\gamma'_1, \dots, \gamma'_n$, a natural gluing procedure is given in this case by simply summing the contributions over the entire lattice geometry,
\begin{equation} \label{eq:glued-deformation}
    F(\phi) = F_1(\phi) + \dots + F_n(\phi).
\end{equation}
With such a procedure, one may expect that deformations that are only exponentially localized near each operator lead to a similar asymptotic variance floor.
We here work only with deformations that are strictly localized, leaving a more general procedure to future work.

In the case of interpolating operators charged under a global $U(1)$ symmetry, the locality constraint is crucial to rule out a trivial deformation that solves the one-point function.
In particular, such a symmetry acts on an operator of charge $q$ as
\begin{equation}
    \obs \longrightarrow e^{i q \omega} \obs,
\end{equation}
for a rotation by $\omega$. At the same time, it decomposes field spaces into orbits that rotate in the same way; assigning the global coordinate $\vartheta$ along this pure-symmetry direction, then deforming each orbit in field space according to $\vartheta+i\kappa$ changes the magnitude of $\obs$ by
\begin{equation}
  |\obs|\longrightarrow e^{-q\kappa}|\obs|.
  \label{eq:global-orbit}
\end{equation}
Sending $\kappa \to \infty$ trivially gives a deformed observable $\defobs = 0$ with zero variance whenever $q > 0$.
While this is a valid way to observe that one-point functions of charged operators are identically zero, it is unhelpful when constructing $n$-point functions with no net $U(1)$ charge.
A local deformation is instead forced to suppress the local fluctuations, and can later be glued to give useful deformations for $n$-point correlation functions.

Other symmetries can be exploited to reduce the number of contours that have to be learned.
Translation symmetry is critical in combining local deformations for arbitrary $n$-point function arrangements; the learned deformation for each one-point function can simply be translated to the respective location of each interpolating operator in the target $n$-point function.
Similarly, charge conjugation symmetry allows an optimized deformation for an interpolating operator of a given charge to be related to an optimized deformation for an operator of opposite charge by negating the imaginary component of the deformed field.
For vertical deformations as in \eqref{eq:vertical-deform} this is achieved by replacing $F(\phi) \to -F(\phi)$. Combining these concepts, we concretely propose to define deformations for $n$-point functions of operators $\obs_1$, \dots, $\obs_n$ by individually optimizing deformations for each operator localized at the origin, then apply lattice translations and glue the learned deformations by summing their imaginary components; charge conjugation symmetry can be used to reduce the number of individual operators that need to be learned.

In Section~\ref{sec:results} we test the efficacy of this proposed construction, finding for example that deformed two-point functions constructed by gluing one-point deformations match both the structure and variance improvement factor of a directly optimized deformation for two-point functions, across all separations tested.

\subsection{Optimization}
\label{sec:optimization}
We denote the second-moment term to be optimized by
\begin{equation} \label{eq:variance-objective}
    \mathcal{L} = \ang{\abs{\tobs}^2e^{-2S_{\rm pen}}}.
\end{equation}
Throughout the paper, we refer to this as the full variance objective. As $\mathcal{L}$ is an expectation value with respect to the original measure, it can be numerically optimized using ordinary Monte Carlo estimates from configurations sampled without deformation.
Previous works have replaced the full variance objective with either the real or imaginary variance alone, when optimizing for the respective components of correlation functions directly.
Given that here we aim to optimize for interpolating operators that are multiplied together, both components of the variance are relevant for optimization.

\subsection*{A series of approximations}
To derive cheaper, and in some cases analytic, results for the optimal contour deformation, we also test a series of approximations to $\mathcal{L}$.
Each approximation builds on the previous one, leading to increasingly simple variance-reduction objectives. In the referenced appendices, each objective is worked out in detail for the three theories introduced in Section~\ref{sec:theories}.

\begin{enumerate}[label=A\arabic*., ref=A\arabic*]
  \item \label{approx:weak-correlation}
  \textit{Weak correlation between operator and penalty.}
  If $|\tobs|^2$ and $e^{-2S_{\rm pen}}$ are only weakly correlated, the expectation value factorizes,
  \begin{equation}
    \ang{|\tobs|^2e^{-2S_{\rm pen}}}
    \simeq
    \ang{|\tobs|^2}\ang{e^{-2S_{\rm pen}}},
    \label{eq:factorization-approximation}
  \end{equation}
  so that the deformation is fixed by the penalty term alone (Appendix~\ref{app:approx-one}).

  \item \label{approx:small-fluctuations}
  \textit{Small fluctuations of the sampled fields.}
  Using relevant saddle-point or mean-field approximations, which generically integrate out or drop field fluctuations, the ensemble average in the penalty term can be replaced by a suitable constant. We also at this stage assume field-independent deformations $F$.
  We write the corresponding approximation as
  \begin{equation}
    \ang{|\tobs|^2e^{-2S_{\rm pen}}}
    \simeq
    \ang{|\tobs|^2}e^{-2S_{\rm pen}^{(2)}},
  \end{equation}
  where $S_{\rm pen}^{(2)}$ is then deterministic and requires no sampling at all (Appendix~\ref{app:approx-two}).

  \item \label{approx:smooth-field}
  \textit{Smooth deformation field.}
  If the deformation varies slowly between neighboring sites, a gradient expansion applies and we obtain a further refined approximation
  \begin{equation}
      \ang{|\tobs|^2e^{-2S_{\rm pen}}}
    \simeq
    \ang{|\tobs|^2}e^{-2S_{\rm pen}^{(3)}}.
  \end{equation}
  In the angular theories, $\cosh(F_{x+\hat\mu}-F_x)-1=\tfrac12(F_{x+\hat\mu}-F_x)^2+\mathcal{O}((\nabla F)^4)$, so the penalty approximation reduces to a weighted discrete Dirichlet energy, $S_{\rm pen}^{(3)}[F] \propto E[F] = \sum_{x,\mu} (\delta_\mu F_x)^2$ (Appendix~\ref{app:approx-three}).
\end{enumerate}

The approximations all begin by assuming independence of the observable and path-integral weights.
We find below that this is sufficient to determine the shape of the deformation field, but not its optimal magnitude, which depends on correlations between the variance contributed by the operator and the action.
This suggests a two-step procedure for optimization using these approximations:

\begin{enumerate}[label=Step \arabic*:, widest=2, leftmargin=*]
  \item A normalized profile $f_x$ is obtained by training or minimizing the corresponding penalty-only objective.
This is $\ang{e^{-2S_{\rm pen}}}$ for Approximation~\ref{approx:weak-correlation} and its deterministic counterparts for Approximations~\ref{approx:small-fluctuations} and~\ref{approx:smooth-field}, subject to the local support condition of Section~\ref{sec:one-point} and fixing $|f_s|=1$ at the site $s$ around which $\obs$ is localized. 
The source normalization is essential, since $f=0$ is otherwise a stationary solution of the penalty-only problem, and the support condition additionally removes the constant zero mode that a periodic lattice Laplacian would possess.
\item The profile is frozen, the deformation is taken to be $F_x=\alpha f_x$, and the single scale $\alpha$ is optimized against the \emph{full} variance objective of \eqref{eq:variance-objective}, estimated on the sampled ensemble.
The optimized scale is denoted by $\alpha_\star$. 
\end{enumerate}

The scale is therefore always set by the exact variance objective, for all three approximations, and only the shape is inherited from the approximation.
This split is what makes the approximations usable: as we will show in Section~\ref{sec:results}, the operator--penalty correlations and field fluctuations discarded by \eqref{eq:factorization-approximation} affect the amplitude strongly, but the shape only weakly.

\section{Theories tested}
\label{sec:theories}
We consider three theories covering a variety of choices for the field variables: complex scalar field theory, the $XY$ model, and the $\mathbb{CP}^{2}$ non-linear sigma model.
In the first two cases, polar/angular coordinates are used to define the deformations; the third case tests the same ideas on a curved compact manifold whose parameterization is discussed below.
Numerical tests are performed in one, two, and three spacetime dimensions in order to expose the effect of dimensionality on the scaling of contour deformation results.
The phase structure of the theories also varies significantly, giving a useful test of the effect this has on learned deformations.
The scalar field theory converges to a Gaussian continuum limit in all dimensions at zero bare mass, $m_0 \to 0$; the $XY$ model reaches a simple continuous-time limit in 1D as the coupling $\beta \to \infty$~\cite{Villain:1974ir}, but features a BKT transition in 2D~\cite{Berezinskii:1970pzv,Kosterlitz:1973xp,Kosterlitz:1974nba} and a continuous transition in 3D~\cite{Campostrini:2000iw}, both at finite $\beta$; the $\mathbb{CP}^2$ model in 1D reaches a simple continuous-time limit as $\beta \to \infty$, is asymptotically free with a gapped continuum limit at $\beta \to \infty$ in 2D~\cite{Polyakov:1975rr,DAdda:1978vbw}, and features a weakly first-order phase transition at finite $\beta$ in 3D~\cite{Pelissetto:2019cpn}.

Below we state the formulation of each theory, along with the relevant interpolating operators, and the penalty action of \eqref{eq:penalty-action}. 
The objectives associated with each theory for all Approximations~\ref{approx:weak-correlation}--\ref{approx:smooth-field} are collected in Appendix~\ref{app:approximation-objectives}.
We always assume a periodic, $d$-dimensional lattice geometry with side length $L \in \mathbb{Z}$ in lattice units.
Sums over $x$ enumerate all $L^d$ sites.

\subsection{Complex scalar field theory}
The complex scalar field takes values $\phi_x\in\mathbb{C}$ on each site $x$.
Since the deformation requires real integration coordinates, we work in polar variables, $\phi_x=R_xe^{i\theta_x}$ with $R_x\geq0$ and $\theta_x\in[0,2\pi)$.
Here we focus on the free theory, for which the nearest-neighbor action in this parameterization reads
\begin{equation}
  S_\phi=\sum_x \left[ (m_0^2+2d)R_x^2
  -2\sum_{\mu=1}^d R_xR_{x+\hat\mu}\cos(\theta_x-\theta_{x+\hat\mu}) \right],
  \label{eq:scalar-action}
\end{equation}
with bare mass $m_0$ and site measure $R_x\,dR_x\,d\theta_x$.
The target observables are the correlation functions of point-source interpolating operators $\obs_s = R_s e^{i\theta_s}$, localized at sites $s$, and their conjugates which carry opposite charge under the global $U(1)$.
The theory is free, so the two-point correlator is the exact lattice propagator and provides a reference value for the deformed estimator.

We deform the angular coordinate only, leaving the radial coordinate and hence the measure untouched,
\begin{equation}
  \tilde\theta_x=\theta_x+iF_x,\qquad F_x\in\mathbb{R}.
  \label{eq:scalar-deformation}
\end{equation}
For a field-independent $F$ this is a pure shift of the angular coordinates, and the Jacobian of the deformation is trivial, $\det J=1$.
Writing the lattice gradients of the field and shift variables respectively as $\delta_\mu\theta_x=\theta_{x+\hat\mu}-\theta_x$ and $\delta_\mu F_x=F_{x+\hat\mu}-F_x$, the penalty action is
\begin{equation}
\begin{aligned}
  S_{\rm pen}^\phi=\Re\Delta S_\phi
  ={}&-2\sum_{x,\mu}R_xR_{x+\hat\mu}
  \cos(\delta_\mu\theta_x)[\cosh(\delta_\mu F_x)-1].
\end{aligned}
\label{eq:scalar-re-delta-s}
\end{equation}
Notably, the structure of the penalty action is similar to the original action, with modified per-link weights set by the gradients of the field $F_x$.
The deformed interpolating operator at the source is
\begin{equation}
  \widetilde{\obs}_s=e^{-F_s}R_se^{i\theta_s},\qquad
  |\widetilde{\obs}_s|^2=e^{-2F_s}R_s^2,
  \label{eq:scalar-opf-magnitude}
\end{equation}
so the deformation suppresses the operator magnitude exponentially through its value at the source alone.
It is this structure in particular that motivates deforming the angular coordinate, following a strategy previously applied to this theory in one dimension~\cite{Detmold:2020ncp}.

\subsection{\texorpdfstring{$XY$}{XY} model}
The $XY$ model is the non-linear sigma model obtained by fixing the field magnitude of a single-component complex scalar field theory.
Working again with the angular parameterization, $\theta_x \in [0, 2\pi)$, the nearest-neighbor $XY$ action is defined by
\begin{equation}
  S_{XY}
  =-\beta\sum_{x,\mu}\cos(\delta_\mu\theta_x),
  \label{eq:xy-action}
\end{equation}
in terms of a coupling $\beta$.
This theory serves as a standard laboratory for vortex effects, notably the vortex-driven Kosterlitz-Thouless transition in two dimensions.

Deformations are again parameterized by \eqref{eq:scalar-deformation}.
The penalty action is analogous to the case of the complex scalar field theory,
\begin{equation}
  S_{\rm pen}^{XY}=\Re\Delta S_{XY}
  =-\beta\sum_{x,\mu}\cos(\delta_\mu\theta_x)[\cosh(\delta_\mu F_x)-1].
  \label{eq:xy-re-delta-s}
\end{equation}
In this case, the target observables are the correlation functions of the charge-one interpolating operators $\obs_s=e^{i\theta_s}$ and their conjugates.
The corresponding deformed interpolating operators are given by
\begin{equation}
  \widetilde{\obs}_s=e^{-F_s}e^{i\theta_s},\qquad
  |\widetilde{\obs}_s|^2=e^{-2F_s}.
  \label{eq:xy-opf-magnitude}
\end{equation}
In contrast to the scalar case, the magnitudes of the deformed interpolators are fully independent of the configuration at fixed $F$.

\subsection{\texorpdfstring{$\mathbb{CP}^{N}$}{CP(N)} non-linear sigma model}
\label{sec:cpn}
The $\mathbb{CP}^{N}$ model supplies an interacting test case with a curved target space and a local $U(1)$ redundancy.
We use the auxiliary-gauge action throughout,
\begin{equation}
  S_{\rm g}=-2\beta\sum_{x,\mu}\Re\!\left[
  e^{i\lambda_{x,\mu}}z_{x+\hat\mu}^{\dagger}z_x\right],
  \label{eq:cpn-gauge-action}
\end{equation}
defined in terms of a field of normalized complex vectors,
\begin{equation}
  z_x=(z_{x,0},\ldots,z_{x,N})\in\mathbb{C}^{N+1},\qquad
  z_x^\dagger z_x=1,
  \label{eq:cpn-field}
\end{equation}
and auxiliary gauge fields $\lambda_{x,\mu} \in [0, 2 \pi)$.
The $\mathbb{CP}^N$ fields $z_x$ are integrated with the uniform measure on the sphere $S^{2N+1}$ defined by \eqref{eq:cpn-field} at each site, while the gauge fields $\lambda_{x,\mu}$ are integrated with the uniform measure $d\lambda_{x,\mu}/2\pi$ on each link.
The action \eqref{eq:cpn-gauge-action} is manifestly invariant under the local $U(1)$ rotations
\begin{equation}
    z_x \to e^{i\chi_x}z_x, \qquad \lambda_{x,\mu} \to \lambda_{x,\mu} + \delta_\mu \chi_x.
\end{equation}
This action and the equivalent quartic discretization differ at finite lattice spacing but share the same classical continuum limit.

We leave $\lambda_{x,\mu}$ undeformed throughout. Complexifying the constrained field $z_x$ requires a real embedding that preserves the unit-norm condition in \eqref{eq:cpn-field}; we interleave the real and imaginary components of each \emph{color} $a \in \{0, \dots, N\}$ into a real vector $X_x = (\Re z_{x,0},\Im z_{x,0}, \dots, \Re z_{x,N},\Im z_{x,N})$, with blocks $X_{x,a}=(\Re z_{x,a},\Im z_{x,a})$.
Let $\Omega$ act on every such block as the matrix $\begin{bsmallmatrix} 0 & -1 \\ 1 & 0 \end{bsmallmatrix}$,\footnote{This matrix implements the action of the imaginary unit $i$ in the coordinate space.} and assign a real deformation component $F_{x,a}$ to each color.
The complexified configuration is then
\begin{equation}
  Y_{x,a}=F_{x,a}\Omega X_{x,a},\qquad
  \Lambda_x=\sqrt{1+Y_x\cdot Y_x},\qquad
  \widetilde X_x=\Lambda_xX_x+iY_x,
  \label{eq:cpn-deformation}
\end{equation}
which obeys $\widetilde X_x\cdot\widetilde X_x=1$ because $X_x\cdot Y_x=0$.
With $r_{x,a}=|z_{x,a}|^2$ one has $\Lambda_x=\sqrt{1+\sum_ar_{x,a}F_{x,a}^2}$.
In terms of $z_{x,a}$ and $\bar z_{x,a}$ this reads
\begin{equation}
  \widetilde z_{x,a}=(\Lambda_x-F_{x,a})z_{x,a},\qquad
  \widetilde{\bar z}_{x,a}=(\Lambda_x+F_{x,a})\bar z_{x,a}.
  \label{eq:cpn-component-deformation}
\end{equation}
After deforming, $\bar z$ must be considered an independent variable from the original $z$. Inserting \eqref{eq:cpn-component-deformation} into \eqref{eq:cpn-gauge-action} gives the analytic continuation of the action.
We only use deformations whose components have the same magnitude $|F_x|$ at each site, differing between colors by a sign as specified in \eqref{eq:cpn-source-direction}, so that $\Lambda_x=\sqrt{1+|F_x|^2}$ is independent of both the color and the configuration. Each color block of \eqref{eq:cpn-deformation} is then the fixed map $A_{x,a}=\Lambda_x\mathbb{1}+iF_{x,a}\Omega$ with $A^{T}A=\mathbb{1}$ and $\det A=\Lambda_x^2-F_{x,a}^2=1$; being complex orthogonal it preserves $\widetilde X_x\cdot\widetilde X_x$ and the measure induced on the constrained chart, so $\det J=1$ exactly. The cross terms generated on each link are purely imaginary and drop from the real part, leaving the exact penalty action
\begin{equation}
  S_{\rm pen}^{\rm g}=\Re\Delta S_{\rm g}
  =-2\beta\sum_{x,\mu,a}K_{x,\mu,a}B_{x,\mu,a},
  \qquad
  \begin{aligned}
    K_{x,\mu,a}&=\Re\!\left[e^{i\lambda_{x,\mu}}\bar z_{x+\hat\mu,a}z_{x,a}\right],\\
    B_{x,\mu,a}&=\Lambda_x\Lambda_{x+\hat\mu}-F_{x,a}F_{x+\hat\mu,a}-1.
  \end{aligned}
  \label{eq:cpn-gauge-penalty}
\end{equation}
In direct analogy with \eqref{eq:scalar-re-delta-s}, the structure is similar to the original action with $B$ providing a per-link rescaling of the contributed factors $K$.

As the interpolating operator we take the mean-subtracted bilinear
\begin{equation}
  P_{ij}(s)=z_{s,i}\bar z_{s,j}-\frac{\delta_{ij}}{N+1},
  \label{eq:cpn-opf}
\end{equation}
where the subtraction sets the one-point expectation value to zero.
Under the deformation in \eqref{eq:cpn-component-deformation}, the bilinear is deformed to
\begin{equation}
  z_{s,i}\bar z_{s,j}\longmapsto(\Lambda_s-F_{s,i})(\Lambda_s+F_{s,j})\,z_{s,i}\bar z_{s,j},
  \label{eq:cpn-opf-deformation}
\end{equation}
so that an off-diagonal operator is naturally suppressed by deformations of opposite sign in the two color components it selects.
Unlike \eqref{eq:scalar-opf-magnitude} and \eqref{eq:xy-opf-magnitude}, this suppression is only algebraic in $F_s$, which limits the attainable noise reduction as shown in Section~\ref{sec:opf-optimization}.
The operator carries unit charge under the global $U(1)$ rotating the relative phase of colors $i$ and $j$, and a constant deformation along that direction
gives $B_{x,\mu,a}=0$ identically; locality again rules out this trivial deformation.

\section{Numerical results}
\label{sec:results}

\begin{figure}[t]
  \centering
  \begin{minipage}[t]{0.454\linewidth}
    \vspace{0pt}\centering
    \includegraphics[width=\linewidth]{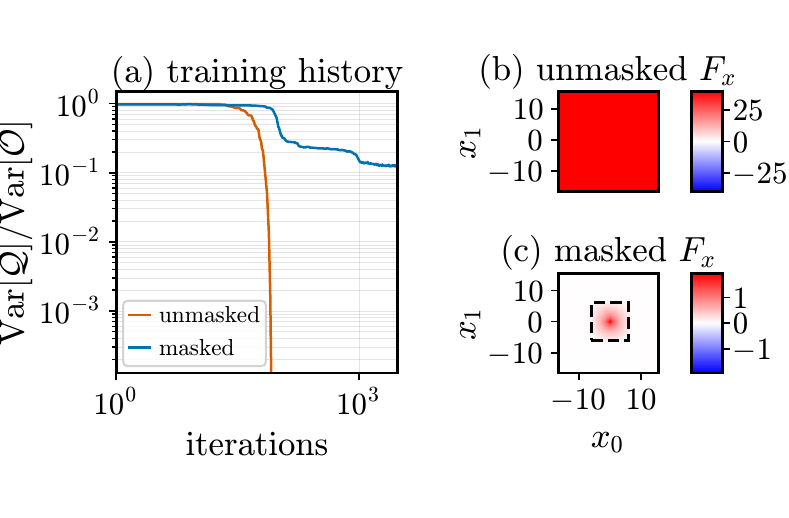}
  \end{minipage}\hfill
  \begin{minipage}[t]{0.527\linewidth}
    \vspace{0pt}\centering
    \includegraphics[width=\linewidth]{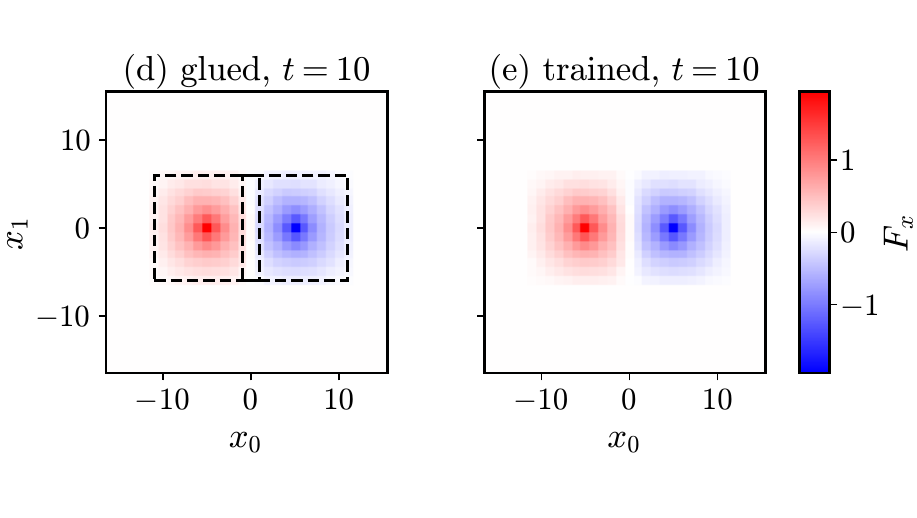}
  \end{minipage}
  \caption{Locality, the global orbit, and glued vs trained deformations for the $XY$ one-point function $e^{i\theta_0}$ ($\beta=0.65$, $32^2$).
  (a) Direct variance-minimization training with (blue) and without (vermilion) masking.
  (b) Without the mask, training converges to the global $U(1)$ mode identified in \eqref{eq:global-orbit}.
  (c) With the mask, the field localizes at the source.
  (d) Deformation obtained by gluing translated (and conjugated) copies of the masked profile at separation $t=10$ via \eqref{eq:glued-deformation}; (e) Deformation obtained by training using the full two-point function directly at that separation.
  Profiles (d) and (e) agree well in structure and both give a variance ratio $0.0199$.
  }
  \label{fig:xy-opf-locality}
\end{figure}

In all numerical tests, we optimize each one-point deformation with its source at the lattice origin, $s=0$.
Accordingly, a subscript $0$ on site-dependent quantities in this section denotes evaluation at the source.
All results are for field-independent vertical deformations until Section~\ref{sec:field-dependent}.
The locality condition of Section~\ref{sec:one-point} is imposed numerically by a \emph{support mask} $\mathcal{M}_R$, a box of size $(2R+1)^d$ (i.e., a radius $R$) about the source $s$,
\begin{equation}
  \mathcal{M}_R=\bigl\{\,x\ :\ (x_\mu-s_\mu) \bmod L\le R,\ \ \text{for every}\ \mu\,\bigr\}.
  \label{eq:support-mask}
\end{equation}
In practice the deformation field is simply multiplied by the indicator function of $\mathcal{M}_R$ before optimization, so that $F$ vanishes identically outside the mask. The training procedure, including details of ensembles generated and parameterizations of deformations, is discussed in Appendices~\ref{app:approximation-objectives} and~\ref{app:training}.

\subsection{Masked one-point deformations and gluing into correlation functions}
\label{sec:one-point-masking}

Figure~\ref{fig:xy-opf-locality} shows why the locality condition of Section~\ref{sec:one-point} is essential.
Without a support mask, variance training of the $XY$ one-point operator $e^{i\theta_0}$ (panel a) drives the variance down with no sign of saturating, but the learned field (panel b) is almost exactly constant over the whole lattice.
Here the training exploits the trivial global $U(1)$ direction of \eqref{eq:global-orbit}, which costs no penalty because it is constant from link to link, and suppresses the operator's magnitude everywhere.
It carries no local information and cannot be transplanted to a neutral correlator; for example, a simple superposition of deformations at the source and sink in a two-point function automatically cancels the effect of this global mode.
Restricting the deformation to the support mask $\mathcal{M}_R$ of \eqref{eq:support-mask} removes this irrelevant global mode (panel c), and the field now localizes near the source.
The attainable variance reduction is correspondingly much smaller, saturating at a variance ratio $0.126$.
The resulting deformation, however, captures the direction and scale that actually survive when deformations are combined into correlation functions.
We observe analogous behavior when comparing optimization of masked versus unmasked deformations of the off-diagonal one-point functions in $\mathbb{CP}^2$ in Appendix~\ref{app:locality}.
All remaining results use masked, local deformations.

\begin{figure}[t]
  \centering
  \includegraphics[width=0.96\linewidth]{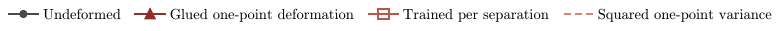}\par
  \vspace{0.04in}
  \makebox[\linewidth][c]{%
    \includegraphics[height=1.95in]{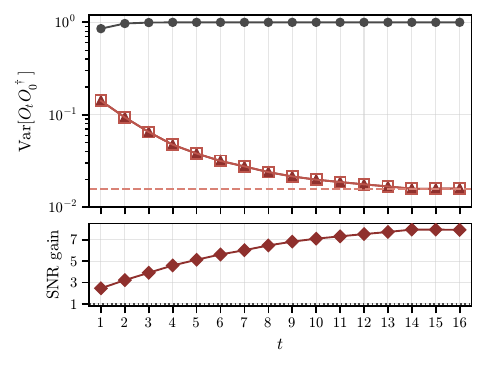}\hspace{0.15in}%
    \includegraphics[height=1.95in]{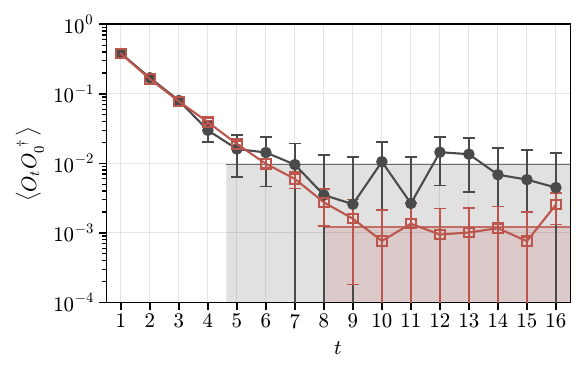}%
  }
  \caption{Comparison of variance and signal for the $XY$ two-point function $C(t)=\ang{O_t O^\dagger_0}$ ($\beta=0.65$, $32^2$, $N_s=10688$), where $O_t \equiv e^{-i\theta_{(0,t)}}$, measured without deformations, using glued one-point deformations, and using two-point deformations trained per separation.
  Left: variance for each estimator over all time separations and the gain in SNR, measured as the ratio of the standard error of the undeformed observable to that of the glued estimator; the dashed line is the squared one-point variance.
  Right: measured $C(t)$ for the undeformed estimator and for the deformed observable trained per separation; the glued-deformations estimator gives indistinguishable results.
  Dark-gray and red horizontal bands mark their respective constant noise floors, estimated as the variance of the respective one-point functions divided by $\sqrt{N_s}$.
  }
  \label{fig:two-point-stn}
\end{figure}

The remaining panels (d)--(e) demonstrate our gluing procedure for a two-point function with separation $t=10$, compared to directly optimizing the deformation for the same two-point function.
The gluing sums translated and charge-conjugated copies of the masked one-point deformation at the source and sink, producing a deformation field almost identical to the field learned by direct training, with both deformed observables leading to the same factor $0.0199$ in the variance ratio.

We extend this same construction to all separations $t \in [1, 16]$, using the same learned one-point deformation for the gluing procedure in all cases.
This is compared against deformations trained directly on the two-point function at each $t$.
The left panel of Figure~\ref{fig:two-point-stn} shows that the improved variance achieved by the deformed observable is nearly identical between the two approaches for all measured time separations, including those for which the two masks overlap significantly.
At large separation, \eqref{eq:var-scaling} and the locality of the masked deformations predict that the two-point variance ratio tends to the product of the source and sink one-point ratios, or the square of the one-point ratio for these conjugate operators.
The $XY$ one-point variance ratio $0.126$ therefore predicts an asymptotic two-point ratio $0.126^2 = 0.0159$, which agrees well with the measured ratio $\simeq0.016$ at the largest separations.

The right panel of Figure~\ref{fig:two-point-stn} shows the consequence for the two-point signal-to-noise problem.
The undeformed variance has an approximately constant floor while the signal decays exponentially, so the signal is lost in the noise after $t\simeq6$.
The optimized deformations lower the variance floor by a factor of $\simeq60$ without changing the mean correlator.
This improves precision at all separations, and in particular extends the usable time window to about $t\simeq9$ in this sample.
These results demonstrate that the procedure of gluing one-point deformations is nearly optimal in this setting---matching the gains of direct optimization---and is highly predictive, allowing the asymptotic noise floor to be identified a priori.
The results below therefore focus on strategies for better and more efficient optimization in just the one-point case.

\subsection{Approximate objectives for optimizing the one-point deformation}
\label{sec:opf-optimization}

The results in Figure~\ref{fig:xy-opf-locality} minimize the full variance objective.
We next test the validity of Approximations~\ref{approx:weak-correlation}--\ref{approx:smooth-field} as a proxy for training the full variance.
For each approximation, we use the two-stage procedure outlined above, optimizing first the normalized profile of the deformation using the approximation, then optimizing the single scale parameter using the full variance objective.
An example of both stages of minimization is illustrated in Appendix~\ref{app:training}.
In particular, we note that convergence of the overall scale factor requires only a few optimization steps, whereas the majority of the training steps are spent optimizing the normalized profile.
This motivates the use of these cost-effective approximations, which may be especially useful in cases where sampling or evaluating the action in the full theory is expensive.

\begin{figure}[t]
  \centering
  \includegraphics[width=0.96\linewidth]{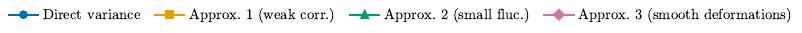}\par
  \vspace{0.04in}
  \begin{minipage}[t]{0.33\linewidth}
    \vspace{0pt}\centering
    {\small\textbf{(a) complex scalar, $d=3$, $L=16$, $m_0=0.67$}}\par
    \vspace{0.03in}
    \includegraphics[width=\linewidth]{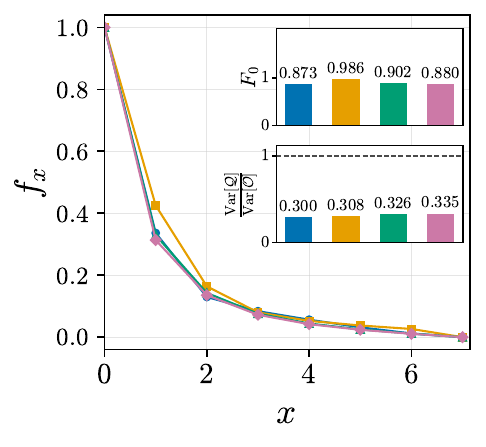}
  \end{minipage}\hfill
  \begin{minipage}[t]{0.33\linewidth}
    \vspace{0pt}\centering
    {\small\textbf{(b) $XY$ model, $d=3$, $L=16$, $\beta=0.40$}}\par
    \vspace{0.03in}
    \includegraphics[width=\linewidth]{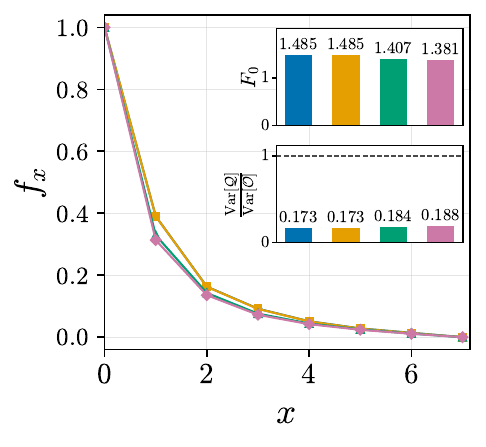}
  \end{minipage}\hfill
  \begin{minipage}[t]{0.33\linewidth}
    \vspace{0pt}\centering
    {\small\textbf{(c) $\mathbb{CP}^{2}$ model, $d=3$, $L=16$, $\beta=1.8$}}\par
    \vspace{0.03in}
    \includegraphics[width=\linewidth]{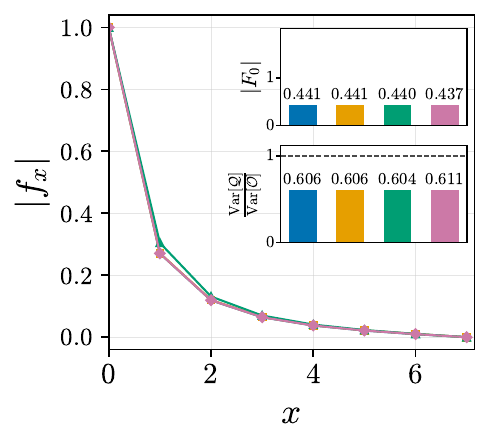}
  \end{minipage}
  \caption{One-dimensional slices of the normalized masked one-point profile $f_x$ along one lattice axis ($x\geq0$), one representative ensemble per model in $d=3$: (a) the complex scalar field $\phi_x$ ($L=16$, bare mass $m_0=0.67$); (b) $XY$, disordered phase ($L=16$, $\beta=0.40$); (c) the $\mathbb{CP}^2$ deformation magnitude $|f_x|$, disordered phase ($L=16$, $\beta=1.8$).
  Each curve is normalized to one at the source.
  Curves compare direct variance minimization with Approximations~\ref{approx:weak-correlation}--\ref{approx:smooth-field}.
  The insets show the fitted source scale $F_0$ (top) and achieved variance ratio $\var{\defobs}/\var{\obs}$ (bottom) for each objective, using the colors and left-to-right order of the legend; all amplitudes are set using the full variance objective.
  The dashed line at variance ratio one marks the undeformed case.
  For $\mathbb{CP}^2$ the deformation is collinear with the source direction at every site, so $|f_x|$ is the signed projection over its color components, and the quoted source scale is $|F_0|$.
  Both inset scales are shared across the three theories.}
  \label{fig:radial-profiles}
\end{figure}

Figure~\ref{fig:radial-profiles} compares the normalized masked one-point profiles obtained by direct variance minimization and by Approximations~\ref{approx:weak-correlation}--\ref{approx:smooth-field} in all three theories, together with their fitted source scales and variance ratios.
Across all three theories tested, we find very close agreement, both in the normalized profile and in the total variance ratio achieved after also optimizing the overall scale.

The near-identical variance, despite visible differences in the approximated profile, is explained by separating the contributions to the variance from the operator and the action terms.
The deformed operator responds to the deformation only through its value at the source: its magnitude is reduced by a factor of $e^{-F_0}$ for the scalar and $XY$ operators and is set by the factor $(\Lambda_0 - F_{0,a})(\Lambda_0 + F_{0,b})$ for the $\mathbb{CP}^2$ operator $P_{ab}(0)$.
In all cases, the profile away from the source enters the objective through the action penalty alone, and since the penalty is stationary at the optimized profile, any deviations from the optimized shape contribute to the variance only at second order.
The objective is correspondingly far more sensitive to the amplitude at the source than to the shape, exactly as Figure~\ref{fig:radial-profiles} shows.
The methods disagree visibly near the $XY$ source, yet their fitted $F_0$ values range only from $1.38$ to $1.49$, and their variance ratios from $0.173$ to $0.188$.
This also explains why the two-stage procedure of Approximation~\ref{approx:weak-correlation} works well: an approximately correct shape suffices, provided the amplitude is set by the full objective.
Appendix~\ref{app:opf-scaling} provides further evidence and comparisons of results based on this understanding.

Remarkably, the profiles returned by Approximations~\ref{approx:small-fluctuations} and~\ref{approx:smooth-field} are approximately optimal, despite carrying no dynamical information about the theory.
In the case of~\ref{approx:smooth-field}, for example, the profile reduces to the masked lattice Green's function detailed in the following section.
This is fixed by the dimension and the support radius alone, and these curves in panels (a) and (b) are identical despite describing different theories at different couplings; the theory enters only through the fitted amplitude.
Combined with gluing, the construction for all $n$-point correlation functions therefore reduces to an analytic profile plus a single number per ensemble, which then serves every source--sink separation.

The $\mathbb{CP}^2$ panel marks the limit of this picture.
All four methods there return essentially the same profile and the same modest reduction ($\simeq0.61$), and direct training on the full objective finds nothing better. This suggests that the ceiling is set by a combination of the operator, theory, and use of vertical deformations (here restricted to a common magnitude across colors), rather than by the optimization.
We qualitatively explain the lesser improvement in this case by noting that the deformation suppresses $P_{01}$ only algebraically, through the factor $(\Lambda_0-F_{0,0})(\Lambda_0+F_{0,1})$, rather than exponentially.
Further improvement in $\mathbb{CP}^N$ theories therefore calls for a different deformation ansatz, unless the limit is inherent to the theory itself.

\subsection{Scaling with the mask radius}
\label{sec:mask-radius}

The support radius $R$ is the only free parameter of the masked construction.
Given the effectiveness of Approximation~\ref{approx:smooth-field}, we here derive analytical results based on this approximation to better understand the dependence on $R$, focusing on the simplest case of the $XY$ model.
Writing the deformation as a fixed normalized shape times an amplitude, $F=\alpha f$ with $f_0=1$, the objective in this case is
\begin{equation}
  \mathcal{L}(\alpha)\approx\;e^{-2\alpha}\;e^{\beta\alpha^{2}E[f]},
  \qquad
  E[f]=\sum_{x,\mu}(\delta_\mu f_x)^{2}.
  \label{eq:mask-tradeoff}
\end{equation}
The first factor above is the simple gain from exponentially suppressing the magnitude of $e^{i\theta_0}$ by the amplitude of the deformation at the origin.
The second factor is the penalty paid by perturbing the action; the deformation must return to zero at the edge of its support, incurring an action cost from the differences between neighboring sites.
This cost is encoded in the Dirichlet energy under Approximation~\ref{approx:smooth-field}.
Balancing the two gives the optimum
\begin{equation}
  F_0=\alpha_\star=\frac{1}{\beta\,\mathrm{cap}(R)},
  \qquad
  \frac{\var{\defobs}}{\var{\obs}}\simeq e^{-F_0},
  \label{eq:mask-optimum}
\end{equation}
where $\mathrm{cap}(R)$, the lattice \emph{capacity} of the support, is the smallest Dirichlet energy achievable by the optimized profile within the masked region of radius $R$.

The whole $R$-dependence of \eqref{eq:mask-optimum} is therefore carried by a single geometrical quantity.
Enlarging the mask gives the deformation more room in which to relax back to zero, so the capacity falls, the affordable amplitude grows, and the variance ratio drops.
The capacity also depends on the dimension.
In $d=1$ the capacity falls off inversely with the radius, $\mathrm{cap}(R)\sim1/R$, and in $d=2$ inverse-logarithmically, $\mathrm{cap}(R)\sim1/\ln R$, so that the affordable amplitude $F_0$ grows linearly and logarithmically, respectively; in both cases the reduction improves without limit as the mask is widened.
In $d\geq3$ the capacity of a point source stays finite even when the support is unbounded, and the attainable reduction saturates at a value fixed by $\beta$ alone.
This is closely connected to the finiteness of the massless lattice propagator at the origin above two dimensions, and implies a \emph{geometric} bound on the performance of deformed observables in theories like the $XY$ model for $d \geq 3$.
Escaping this bound requires a different class of deformation rather than better optimization or larger masks.

\begin{figure}[t]
  \centering
  \includegraphics[width=0.96\linewidth,trim=0 3 0 0,clip]{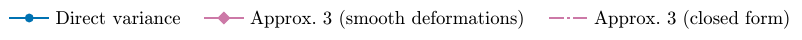}\par
  \includegraphics[width=\linewidth,trim=0 8 0 5,clip]{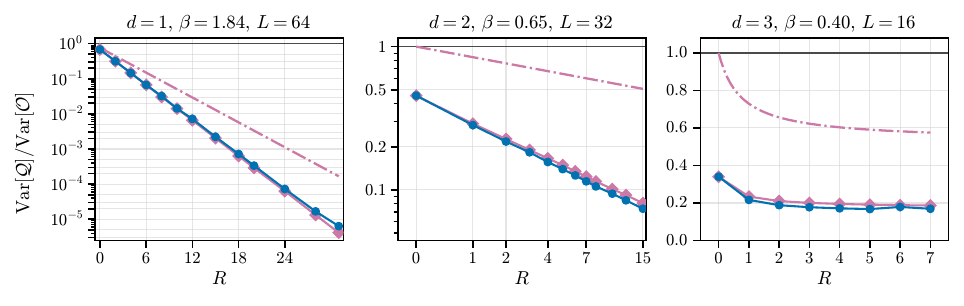}
  \setlength{\abovecaptionskip}{2pt}
  \caption{Dependence of the masked one-point variance reduction on the mask radius $R$, for one representative disordered-phase $XY$ ensemble per dimension.
  Circles: direct minimization of \eqref{eq:variance-objective}; diamonds: Approximation~\ref{approx:smooth-field} with amplitude fixed by the full variance objective; dash-dotted: the closed-form estimate of \eqref{eq:closed-form-ratio}.
  Results in $d=1, 2, 3$ are consistent with exponential, power-law, and asymptotically constant scaling in $R$, respectively.
  }
  \label{fig:mask-radius-scan}
\end{figure}

The argument above rests on the rather extreme Approximation~\ref{approx:smooth-field}.
To test its validity, we return to the full variance objective, training an optimized deformation for a range of mask radii $R$ in the $XY$ model for $d = 1, 2, 3$.
Figure~\ref{fig:mask-radius-scan} compares the variance reduction obtained in this way against the two-stage optimization using the Approximation~\ref{approx:smooth-field} shape and the full closed-form prediction $\exp(-F_0)$ detailed below in \eqref{eq:closed-form-ratio}.
The three panels show the three regimes anticipated above.
In $d=1$ the ratio falls exponentially in $R$ with no sign of saturating, spanning some five decades over the radii probed; in $d=2$ it follows a power of the support radius; and in $d=3$ it drops sharply over $R \lesssim 3$ and then flattens at roughly a fifth of the undeformed variance.
Direct minimization of the full objective and Approximation~\ref{approx:smooth-field} track one another closely throughout, indicating that the lattice Green's function profile is a faithful description of the optimal shape.

The closed-form prediction follows from the analytical Green's function solution on the bounded domain of radius $R$.
Solving for the corresponding Dirichlet energy gives a prediction for $\mathrm{cap}(R)$, and from this the $R$-dependence of the predicted variance ratio
\begin{equation}
  \frac{\var{\defobs}}{\var{\obs}}\approx e^{-F_0}\simeq
  \begin{cases}
    \exp\!\big[-(R+1)/(2\beta)\big], & d=1,\\[2pt]
    (R+1)^{-\eta},\ \ \eta=\dfrac{1}{2\pi\beta}, & d=2,\\[2pt]
    \exp\!\Big[-\dfrac{G_\infty}{\beta}\big(1-(R+1)^{-(d-2)}\big)\Big], & d\geq3,
  \end{cases}
  \label{eq:closed-form-ratio}
\end{equation}
with $G_\infty$ the dimensionless lattice Coulomb-propagator constant.

The closed-form prediction matches the general structure of the measured variance ratio, but not its precise asymptotic scaling.
In particular, the prediction lies systematically above the trained results, and so is a conservative estimate of what the deformation can actually achieve.
The prediction in \eqref{eq:closed-form-ratio} uses the factorization to fix both the shape of the deformation and the amplitude according to
\begin{equation}
  \frac{\var{\defobs}}{\var{\obs}}
  =e^{-2F_0}\,\frac{\ang{\abs{\tobs}^2e^{-2\operatorname{Re}\Delta S_{XY}}}}{\ang{\abs{\tobs}^2}}
  \;\approx\;e^{-2F_0}\ang{e^{-2\operatorname{Re}\Delta S_{XY}}}
  \;\approx\;e^{-2F_0}e^{\beta\alpha^2E[f]} .
\label{eq:xy-ratio-factorization}
\end{equation}
Replacing the sampled average of $e^{-2\operatorname{Re}\Delta S_{XY}}$ by its saddle-point value discards the correlation with the field configuration near the source, explaining the further improvement that is possible by an amplitude $\alpha$ optimized using the full variance expression.
We therefore take \eqref{eq:closed-form-ratio} only as a qualitative indicator of what the mask radius can and cannot do, rather than a prediction of the achievable ratio.
For a given theory and dimension it fixes the functional form of the dependence on $R$, and so determines whether enlarging the support keeps improving the reduction indefinitely or whether the procedure runs into a ceiling.

\begin{figure}[t]
  \centering
  \makebox[\linewidth][c]{\small\textbf{(a) complex scalar}}\par
  \vspace{-0.02cm}
  \includegraphics[width=\linewidth,height=1.5in,trim=0 7 0 2,clip]{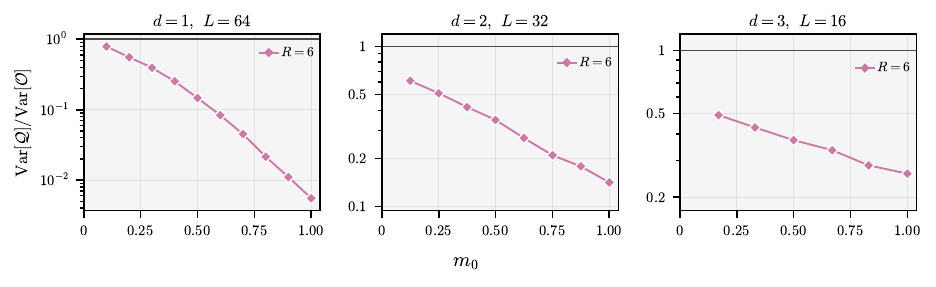}\par
  \vspace{-0.02cm}
  \makebox[\linewidth][c]{\small\textbf{(b) $XY$ model}}\par
  \vspace{-0.02cm}
  \includegraphics[width=\linewidth,height=1.5in,trim=0 7 0 2,clip]{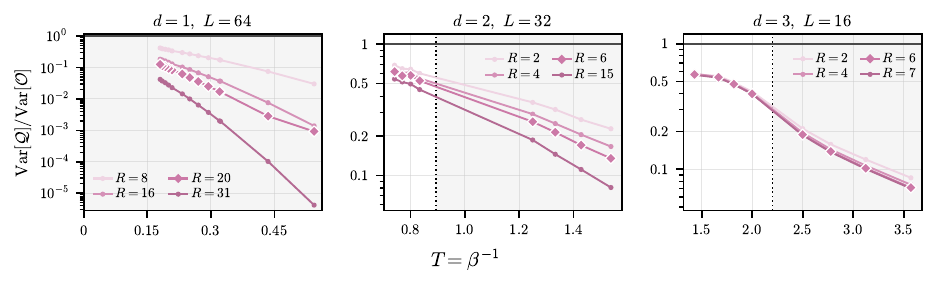}\par
  \vspace{-0.02cm}
  \makebox[\linewidth][c]{\small\textbf{(c) $\mathbb{CP}^{2}$ model}}\par
  \vspace{-0.02cm}
  \includegraphics[width=\linewidth,height=1.5in,trim=0 7 0 2,clip]{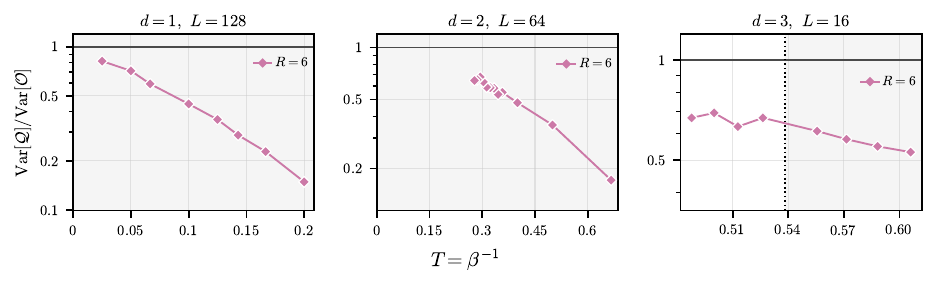}
  \setlength{\abovecaptionskip}{2pt}
  \caption{Variance ratio between the deformed and undeformed observables as a function of bare mass or temperature and dimension.
  All deformed results use Approximation~\ref{approx:smooth-field}.
  Comparisons are presented across $d=1,2,3$ and all three theories: (a) $\mathcal{O} = \phi_0$ in the complex scalar field theory against the bare lattice mass $m_0$, (b) $\mathcal{O} = e^{i\theta_0}$ in the $XY$ model, and (c) $\mathcal{O} = P_{01}(0)$ in the $\mathbb{CP}^2$ model.
  The vertical axes are logarithmic.
  Dotted lines mark the continuum ($m_0=0$) in (a) and $T_{\rm c}$ in (b) and (c); gray shading marks the region to the right of each line.
  Fainter curves in (b) use other mask radii.
  }
  \label{fig:approx3-scaling}
\end{figure}

\subsection{Continuum-limit scaling with temperature and dimension}
\label{sec:cl-scaling}

In the usual lattice approach to the continuum limit, the bare interpolating operators are held fixed while only the action parameters change.
In all three factorized approximations~\ref{approx:weak-correlation}--\ref{approx:smooth-field}, the observable factor then remains the same, while the penalty term that determines the smoothness and shape of the deformation profile changes.
As the coupling between neighboring sites is increased, the penalty on gradients of the deformation field becomes stiffer.
This picture is reinforced by the analytical results for the $XY$ model above, where the optimal field amplitude scales as the inverse of $\beta\,\mathrm{cap}(R)$ with $\beta$ acting as the measure of stiffness.
This qualitative scaling is confirmed in Figure~\ref{fig:approx3-scaling}, where in all cases the variance improvements are less significant in the strong-coupling limit.
This limit is often the continuum limit of interest; in our case, the exceptions are the $XY$ model in $d=2,3$ and the $\mathbb{CP}^2$ model in $d=3$, where a critical point occurs at finite $\beta$.
The scaling is most dramatic in the $d=1$ complex scalar theory and $XY$ models, where the ratio spans orders of magnitude over the range shown, while the other cases are much milder.
This exceptional behavior in $d=1$ is also consistent with the theoretical arguments derived in the $XY$ case.
In all cases, the variance ratio for a \emph{fixed} mask size $R$ approaches a finite continuum value.
On one hand, cases where the continuum ratio is $\Var[\defobs]/\Var[\obs] < 1$ suggest that a useful, modest improvement could be obtained for calculations of interest.
On the other hand, several cases have a ratio that appears to trend towards the no-improvement scenario, $\Var[\defobs]/\Var[\obs] = 1$.
Here these deformations would bring little benefit.
The analytical results in \eqref{eq:closed-form-ratio}, however, also make clear that the mask radius $R$ plays a role in the variance ratio achieved.
For spin models similar to the $XY$ model, it is likely that deformations in $d=1$ and $d=2$ can be systematically improved by enlarging the mask, as observed above.
This is confirmed by the improved variance ratio seen as $R$ is increased for the $XY$ results in Figure~\ref{fig:approx3-scaling}, which extends the observations of the previous section across the full range of temperatures studied.
In particular, the analytical scaling results for $d=1$ indicate that a constant improvement factor can be maintained by scaling the support with the lattice correlation length $\xi$, that is, $R \sim \beta \sim \xi$.
Appendix~\ref{app:physical-radius} details additional results using this physical-units scaling.

\subsection{Field-dependent deformations}
\label{sec:field-dependent}
Lifting the limits reached above calls for a different ansatz rather than a larger mask; the natural generalization is to let the deformation depend on the field configuration itself.
This generalization leads to a field-dependent manifold structure, which generically includes curvature and requires a Jacobian factor to be computed.
Spatial structure makes this expensive, since a generic Jacobian determinant costs cubic time in the number of lattice sites.

Here, we restrict to testing a simpler ansatz in the $XY$ model,
\begin{align}
F_x(\theta)=a_x+b_x\sin\theta_x+c_x\cos\theta_x.
\end{align}
Restricting the dependence of $F_x$ to $\theta_x$ at the same site ensures the Jacobian is diagonal and can be exactly calculated as $\det J=\prod_x[1+i(b_x\cos\theta_x-c_x\sin\theta_x)]$.
This generalization of the previous parameterization is tested for the $XY$ one-point function ($\beta=0.65$, $32^2$).
The aim is to determine whether field dependence lifts the limits to the variance improvement seen in at least one case.

\begin{figure}[t]
  \centering
  \includegraphics[width=0.616\linewidth]{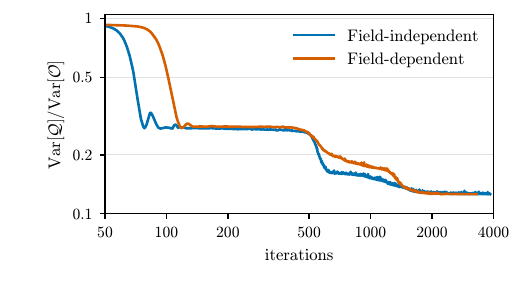}
  \caption{Field-independent versus field-dependent deformations for the $XY$ one-point function $e^{i\theta_0}$ ($\beta=0.65$, $32^2$, $R=6$), both trained directly on the full variance.
  The ratio between the deformed variance and the undeformed variance is shown with respect to iterations.
  Both converge to a variance ratio of about $0.126$.}
  \label{fig:field-dependent}
\end{figure}

Figure~\ref{fig:field-dependent} compares the training history with the field-independent case of Section~\ref{sec:opf-optimization}.
Apart from transient behavior, the two coincide remarkably well.
At the optimum for the field-dependent deformation, we find the constant term $a_0\simeq1.93$ agrees very closely with the field-independent $F_0\simeq2.0$, while $|b_x|,|c_x|\lesssim0.02$.
The achieved variance ratio is also nearly identical.
While this localized test is far from conclusive, it indicates that correlations between sites are an essential part of any missing field dependence.
Field-independent, vertical shift deformations therefore represent an efficient compromise between complexity and gain.
Going beyond the current parameterization will require more sophisticated field-dependent deformations whose Jacobian factors remain tractable.
While the gains for constant deformations are modest, they can be realized in the continuum limit in some of the theories studied and give factors of up to a few in variance.
For measurements limited by noise, this either translates directly to a reduction in the number of measurements to perform or to improved resolution of observables measured at full statistics.

\section{Conclusions}
\label{sec:conclusions}

This work removes one of the main complexities in constructing contour deformations to minimize observable noise.
The critical observation is that at large separations the noise of an $n$-point correlator factors into contributions from fluctuations of each interpolating operator, as in \eqref{eq:var-scaling}.
This factored noise sets the floor beyond which the signal cannot be resolved, so removing these local fluctuations is a necessary ingredient in solving the signal-to-noise problem.
The task then reduces to optimizing the noise of each individual interpolating operator using localized contour deformations, which makes no reference to the full $n$-point function geometry.
The product of noise from the improved operators sets a new noise floor for $n$-point functions, expanding the range over which signals are resolved by a predictable amount, set by the quality of the learned deformations.
The resulting improvement is similar to using smeared or flowed operators, but here preserves the central value and physics of the interpolating operators used, which can for example simplify renormalization or transfer-matrix analyses.

Using the complex scalar field, $XY$, and $\mathbb{CP}^2$ models as testing grounds, we have shown that the factorization carries through for two-point functions, finding that the variance floor and predicted deformation fields match those obtained by directly optimizing deformations on the full correlator.
Imposing a finite support in the form of a mask is necessary to make the one-point deformations mutually compatible, avoiding the issue of unconstrained minimization running off along trivial, global $U(1)$ directions for charged operators.
This masking then enables a gluing procedure that yields deformations for $n$-point functions from one-point deformation fields.
Crucially, this shows that one optimization per operator is enough to serve every correlator geometry, at no additional sampling or training cost.

Turning to the optimization of masked one-point deformations, we have introduced a series of three approximations to the full variance objective, restricted throughout to field-independent, vertical deformations.
These approximations simplify the optimization procedure significantly, while giving very similar results for the achieved variance.
In the case of the final approximation, the shape of the solution is fixed analytically in terms of a masked lattice Green's function, with only a single overall scale factor that can be optimized by variance minimization using only a few steps.
Remarkably, this theory-agnostic Green's function solution closely matches the shape of the deformations obtained from optimizing the full variance.
On the other hand, the analytical prediction of the scale factor from the same approximation does not match the numerically optimized result, lying systematically above it and so providing only a conservative estimate of what the deformation can achieve.
Thus it seems that the shape of the optimal deformation field is largely driven by the smoothness requirement enforced by the penalty term, which is dominated by a simple quadratic function of the differences between neighboring sites.
The optimal scale, in contrast, must balance the correlated noise introduced by the penalty term and the improved operator, which requires numerical optimization.
Together with gluing, this construction effectively reduces this class of deformations to an analytic profile and a single fitted number per operator and theory.

The effect of these optimized deformations varies significantly over theories in different spacetime dimensions $d$.
The final approximation above leads to a prediction of the scaling of the variance ratio achieved by deforming the charged one-point function with lattice spacing, mask radius, and dimension.
The analysis is simplest in the $XY$ model, where we find the attainable variance reduction is set by the lattice capacity of the support, a theory-agnostic geometrical property of the mask, times the stiffness $\beta$ of the theory.
The capacity dictates the dependence on the mask radius, predicting exponential improvement with $R$ in $d=1$, a power law in $d=2$, and saturation to a constant in $d\geq3$.
Meanwhile, the stiffness fixes both the overall scale of the reduction and, non-perturbatively, the approach to the critical or continuum limit.
Approaching a finite-$\beta$ critical point (e.g.\ $d=2, 3$ for the $XY$ model) yields a constant factor reduction in noise that survives in the continuum.
Approaching the asymptotic limit $\beta \to \infty$ yields a constant factor in $d=1$, if $R$ is kept fixed in physical units.
We find that the qualitative scaling given by these analytical results translates to the full results in all three theories.

Two further limitations follow from the observable and the ansatz rather than from the optimization.
Where the operator responds to a vertical deformation only algebraically, instead of exponentially, every strategy tested returns the same profile and the same modest reduction, and direct minimization of the full objective finds nothing better.
Likewise, we find in the $XY$ model that a field-dependent contour which depends only on the field variable at each site being deformed converges to the field-independent solution.
This can be attributed to the fact that the leading penalty fluctuations arise from differences between neighboring sites that such a map cannot compensate. It is also possible that the limit itself is fundamental, as has been shown for some other applications of contour deformations~\cite{Lawrence:2023sfc}.

These scaling results suggest two complementary strategies moving forward.
On one hand, the semi-analytic, Green's function deformations are easily obtained at little cost and reduce the variance of typical correlation functions by factors of a few without changing their physical interpretation.
If these analytical solutions can be extended to the gauge theory case, they would provide immediate practical gains in calculations of Standard Model observables.
On the other hand, the observed saturation in the achievable improvement for higher spacetime dimensions indicates that field-independent deformations may reach a fundamental limit.
Going beyond this limit requires introducing non-trivial field dependence, likely coupling fields across sites.
A natural route is to compose the vertical shift with a learned flow, which couples neighboring sites by construction and whose Jacobian can be kept tractable; the analytic profile found here could then serve as a well-motivated starting point for such a map.
This route uses a learned map that is fundamentally distinct from recently developed noise-reduction methods based on infinitesimal flows~\cite{Bacchio:2022vje,Abbott:2026ylv,Abbott:2026vui}, potentially providing lower-cost or better improvement factors in cases where other approaches may struggle.

\acknowledgments
We thank Donald Huber-Youmans for significant contributions to the development of the coordinate map and deformation structure for the $\mathbb{CP}^N$ model.
We thank William Detmold, Phiala Shanahan, and Michael Wagman for insightful discussions.
This project was partially funded by the European Union (ERC, FoundLatt, 101212401).
Views and opinions expressed are however those of the authors only and do not necessarily reflect those of the European Union or the European Research Council.
Neither the European Union nor the granting authority can be held responsible for them.
RM is supported by UKRI Future Leaders Fellowship MR/T019956/1.
Large language models (Claude and Codex) were used to assist with manuscript editing and code development.
All content was reviewed and verified by the authors, who take full responsibility for it.

\appendix
\section{Profile objectives used in the numerical optimization}
\label{app:approximation-objectives}
This appendix collects the objectives that are minimized for each approximation detailed in Section~\ref{sec:optimization}, across all theories.
We discuss only the objectives used to optimize the normalized profile $f_x$ in Step 1; the optimization of the overall scale in Step 2 always uses the full variance of the target operator.
The target operator is assumed to be localized at site $s$ and the deformation profile is masked in a radius $R$ around this site, so that the normalized profile satisfies
\begin{equation}
  |f_s|=1,\qquad f_x=0\ \ \text{for}\ x\notin\mathcal{M}_R,
  \label{eq:profile-constraints}
\end{equation}
where the mask $\mathcal{M}_R$ is defined in \eqref{eq:support-mask}. For the scalar and $XY$ models the profile has a single real component and the source condition is simply $f_s=1$. For $\mathbb{CP}^{N}$ the profile has one component per color and is pinned at the source to
\begin{equation}
  f_{s,a}=\frac{1-2\delta_{aj}}{\sqrt{N+1}}
  \label{eq:cpn-source-direction}
\end{equation}
for the off-diagonal $P_{ij}$ of \eqref{eq:cpn-opf}, with $|f_x|=\sqrt{\sum_af_{x,a}^2}$. The relative sign gives the two colors selected by $P_{ij}$ the opposing deformations that suppress the operator; spreading the norm equally and taking the profile collinear with $f_s$ at every site gives all components of $F_x$ one common magnitude, the condition used in Section~\ref{sec:cpn} to make $\det J=1$.

\subsection{Weak correlation: penalty-only Monte Carlo objective}
\label{app:approx-one}
Under Approximation~\ref{approx:weak-correlation}, factorizing the objective as in \eqref{eq:factorization-approximation} leaves the profile fixed by the penalty term alone, so the objective to be minimized is 
\begin{equation}
  \mathcal{L}_{A1} =\left\langle e^{-2S_{\rm pen}[f]}\right\rangle.
  \label{eq:penalty-profile}
\end{equation}
The penalty action $S_{\rm pen}$ is determined by the theory at hand---see \eqref{eq:scalar-re-delta-s}, \eqref{eq:xy-re-delta-s} or \eqref{eq:cpn-gauge-penalty}---and the expectation value is estimated on the undeformed ensemble.
This objective is exact for the $XY$ model, where the operator term $|\widetilde{\obs}_s|^2=e^{-2F_s}$ in \eqref{eq:xy-opf-magnitude} is configuration independent.
It is approximate for the scalar and $\mathbb{CP}^N$ cases, where $R_s^2$ and $|\widetilde P_{ij}(s)|^2$ both fluctuate and may correlate with the penalty; these correlations are dropped in this approximation.

\subsection{Small fluctuations: mean field or saddle point}
\label{app:approx-two}
Approximation~\ref{approx:small-fluctuations} replaces the ensemble average of the penalty term in \eqref{eq:penalty-profile} with a suitable approximation depending on the theory.
Where possible, we make a saddle-point approximation, taking the maximum-likelihood field configuration to determine the value of the penalty action.
For the $XY$ and $\mathbb{CP}^N$ theories, this amounts to making the following replacements,
\begin{equation}
  \cos(\delta_\mu\theta_x)\to 1,
  \qquad
  K_{x,\mu,a}\to\frac{1}{n},\quad r_{x,a}\to\frac{1}{n},
  \label{eq:saddle-link-coefficients}
\end{equation}
with $n=N+1$ the number of colors.
In the case of scalar field theory, the saddle-point solution is simply $R_x = 0$, which leads to an objective independent of the deformation field and provides no useful information for its optimization.
Here, we instead choose to make the mean-field replacement
\begin{equation}
    R_xR_{x+\hat\mu}\cos(\delta_\mu\theta_x)\to C_\phi \equiv \ang{R_xR_{x+\hat\mu}\cos(\delta_\mu\theta_x)},
    \label{eq:mean-link-coefficients}
\end{equation}
where $C_\phi$ is measured on the ensembles used for training.

The result of these replacements is an identical objective for optimizing $f_x$ in all three theories.
For the scalar and $XY$ models this is immediate from \eqref{eq:scalar-re-delta-s} and \eqref{eq:xy-re-delta-s}, where the factors multiplying the link contribution $\cosh(\delta_\mu F_x) - 1$ in both cases collect into one global prefactor.
For $\mathbb{CP}^{N}$, the objective depends on the color components only through $|f_x|$, $f_x\cdot f_{x+\hat\mu}$, and the vector structure of $f_s$ at the source, so it is invariant under the rotations fixing $f_s$ and its unique minimizer is collinear with \eqref{eq:cpn-source-direction} at every site, $f_{x,a}=\sqrt n\,q_xf_{s,a}$. This leaves one scalar profile $q_x$, the common magnitude of the color components, with $q_s=1/\sqrt n$ and $\Lambda_x\to\sqrt{1+q_x^2}$.
The substitution $q_x=\sinh u_x$, under which $\Lambda_x=\cosh u_x$, then brings the color sum in \eqref{eq:cpn-gauge-penalty} to the same form,
\begin{equation}
  \frac{1}{n}\sum_a B_{x,\mu,a} = \Lambda_x\Lambda_{x+\hat\mu}-q_xq_{x+\hat\mu}-1
  =\cosh(\delta_\mu u_x)-1 .
  \label{eq:cpn-collinear}
\end{equation}
It is equivalent to minimize the exponential factor $\exp(-2 S_{\rm pen})$ or the exponent $-2S_{\rm pen}^{(2)}$ appearing in it; we choose the latter for simplicity.
Collecting the precise prefactors for every theory, the objective to minimize is then
\begin{equation}
  \mathcal{L}_{A2} = -2S_{\rm pen}^{(2)} =
  c\sum_{x,\mu}\left[\cosh(\delta_\mu u_x)-1\right],
  \qquad
  (u_x,\,c)=
  \begin{cases}
    (f_x,\ 4C_\phi), & \text{scalar},\\
    (f_x,\ 2\beta), & XY,\\
    (\operatorname{arcsinh}q_x,\ 4\beta), & \mathbb{CP}^{N}.
  \end{cases}
  \label{eq:cosh-profile}
\end{equation}
This is convex in $u$.
The overall constant $c$ does not affect the minimizer, so the resulting normalized profile is independent of the coupling; the scalar and $XY$ profiles in fact coincide, and the couplings re-enter only through the amplitude fixed in Step~2.

\subsection{Smooth deformation: Dirichlet energy}
\label{app:approx-three}
Approximation~\ref{approx:smooth-field} expands \eqref{eq:cosh-profile} to quadratic order in the link differences, leaving a discrete Dirichlet energy.
For the scalar and $XY$ models, where $u=f$, the further approximated optimization objective becomes
\begin{equation}
  \mathcal{L}_{A3} = -2S_{\rm pen}^{(3)}[f]=\frac{c}{2}\,E[f],
  \qquad
  E[f]=\sum_{x,\mu}(\delta_\mu f_x)^2.
  \label{eq:dirichlet-profile}
\end{equation}
The optimizer, subject to \eqref{eq:profile-constraints}, is the solution to the lattice Laplace equation within the masked region,
\begin{equation}
  \Delta_{\rm lat}f_x=0,\qquad x\in\mathcal{M}_R\setminus\{s\}.
  \label{eq:lattice-laplace}
\end{equation}
The solution is the masked lattice Green's function for a source at $s$.
The profile is fixed by the dimension $d$ and the radius $R$ alone and carries no information about the theory or its coupling.

For $\mathbb{CP}^{N}$ the same expansion retains the metric factor of the curved target space.
Using $\delta_\mu u_x=\delta_\mu q_x/\sqrt{1+q_x^2}+\mathcal{O}((\delta_\mu q)^2)$,
\begin{equation}
  \mathcal{L}_{A3} = -2S_{\rm pen}^{(3)}[q]=2\beta\sum_{x,\mu}\frac{(\delta_\mu q_x)^2}{1+q_x^2}.
  \label{eq:cpn-smooth-profile}
\end{equation}
This is also positive definite, but no longer a simple quadratic form.
In this work, we obtain the minimizer by numerically optimizing the deformation profile on the free sites.
Only in the small-deformation limit $|f_x|\ll\sqrt n$ does it reduce to the ordinary componentwise Dirichlet penalty, $-2S_{\rm pen}^{(3)}\simeq(2\beta/n)\sum_{x,\mu}|\delta_\mu f_x|^2$.

\begin{table}[t]
  \centering
  \begin{tabular}{llccl}
    \toprule
    Theory & Sampler & $d$ & Geometry & Parameters (count)\\
    \midrule
                        &       & 1 & $64$ & $m_0=0.1$--$1.0$ (10)\\
    complex scalar      & exact & 2 & $32^2$ & $m_0=0.125$--$1.0$ (8)\\
                        &       & 3 & $16^3$ & $m_0=0.17$--$1.0$ (6)\\
    \midrule
         &           & 1 & $64$ & $\beta=1.84$--$5.55$ (13)\\
    $XY$ & heat bath & 2 & $32^2$ & $\beta=0.65$--$1.35$ (8)\\
         &           & 3 & $16^3$ & $\beta=0.28$--$0.70$ (8)\\
    \midrule
                      &     & 1 & $128$ & $\beta=5$--$40$ (8)\\
    $\mathbb{CP}^{2}$ & HMC & 2 & $64^2$ & $\beta=1.5$--$3.6$ (12)\\
                      &     & 3 & $16^3$ & $\beta=1.65$--$2.05$ (8)\\
    \bottomrule
  \end{tabular}
  \caption{Ensembles used in this work.
  The last column gives the scanned range of bare masses or inverse temperatures and, in parentheses, the number of ensembles in that range.
  After thinning, each ensemble retains between 300 and 30,000 configurations, the smaller counts occurring at the strongest couplings.}
  \label{tab:ensembles}
\end{table}

\section{Datasets and training}
\label{app:training}
The ensembles used in this work are summarized in Table~\ref{tab:ensembles}. The scans of Sections~\ref{sec:one-point-masking} and~\ref{sec:mask-radius} and of Appendix~\ref{app:physical-radius} all make use of this common set of ensembles.
Complex-scalar configurations are drawn exactly and independently, using a fast Fourier transform to sample the Gaussian distribution in momentum space.
The $XY$ ensembles use a checkerboard heat bath~\cite{Creutz:1980zw}, exact for the nearest-neighbor action \eqref{eq:xy-action}, and the $\mathbb{CP}^{2}$ ensembles hybrid Monte Carlo~\cite{Duane:1987de} on \eqref{eq:cpn-gauge-action}.
Both evolve $32$--$64$ chains in parallel from a cold start and are thinned by a factor of $2\tau_{\rm int}$, using the slowest relevant mode (the energy density or the magnetization) to identify the autocorrelation time.

\begin{figure}[p]
  \centering
  \includegraphics[width=\linewidth]{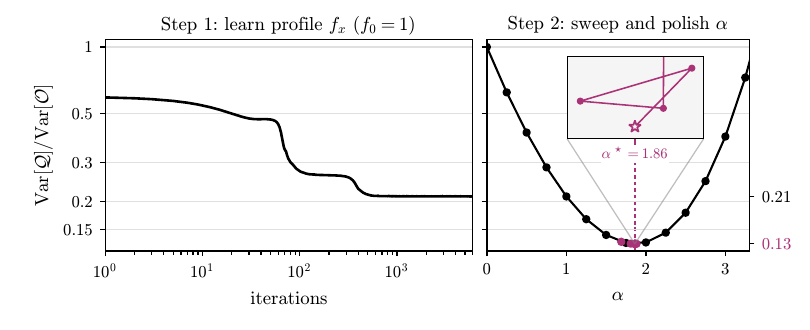}
  \caption{Two-stage optimization of the $XY$ one-point deformation on a $32^2$ lattice at $\beta=0.65$.
  Left: variance ratio at each iteration of the penalty training to learn a normalized profile; the gray line indicates the undeformed case.
  Right: that profile held fixed while its amplitude $F_x=\alpha f_x$ is optimized against the full variance, by the grid sweep (black) and subsequent Brent iterations (magenta) used throughout this work.
  The sweep covers $\alpha\in[-5,5]$ in steps of $0.25$; only its neighborhood of the minimum is shown.
  The inset resolves the four Brent refinement evaluations near the minimum on a vertical scale spanning $8\times10^{-10}$; the open magenta star marks the final evaluation, and the dashed line locates its amplitude $\alpha^\star$ on the main axis. The right-hand ticks mark the variance ratios achieved after Steps 1 and 2.
  }
  \label{fig:training}

  \vspace{1cm}

  \centering
  \includegraphics[width=\linewidth]{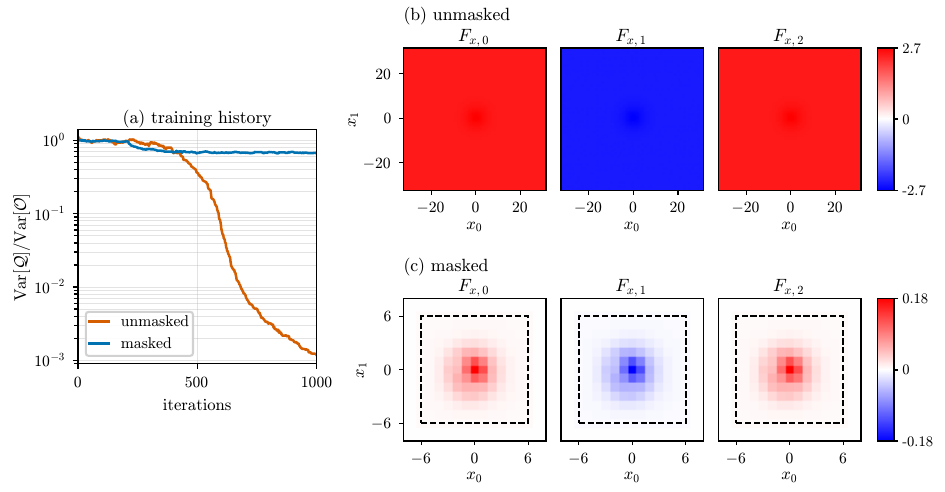}
  \caption{Locality constraint on variance training for the off-diagonal one-point operator $P_{01}(0)$ in the auxiliary-gauge $\mathbb{CP}^{2}$ model ($\beta=3.3$, $64^2$).
  (a) Variance relative to its undeformed value during training, unmasked (vermilion) and masked (blue), the latter with support radius $R=6$.
  (b),(c) Color components $F_{x,i}$ of the learned field, unmasked over the full lattice and masked zoomed to $|x_0|,|x_1|\le 8$, each row on its own color scale.}
  \label{fig:locality}
\end{figure}

The two objectives that are expectation values, the full variance \eqref{eq:variance-objective} and the Monte Carlo penalty~\eqref{eq:penalty-profile}, are minimized by gradient descent on a U-Net parameterization of the deformation field, following~\cite{Lin:2023svo}; circularly padded convolutions over three down- and up-sampling levels, respecting the periodicity of the lattice, with the mask \eqref{eq:support-mask} and the source normalization \eqref{eq:profile-constraints} imposed on the network output.
For training, $80\%$ of each ensemble is used to evaluate gradients and minimize the loss function, while the remaining $20\%$ is held out for monitoring using measurements of the variance averaged over a slide 20-step window. We train with Adam~\cite{Kingma:2014vow} using an initial learning rate of $10^{-3}$, reduced to $3\times10^{-4}$ for $\mathbb{CP}^{2}$.
The learning rate is halved whenever the loss function reaches a plateau, identified by the variance measurements on the held-out set not decreasing significantly (relative movement less than $10^{-3}$) within five consecutive such windows.
After training, the checkpoint with the lowest variance on the held-out set is selected for final evaluation.
The variance ratios we quote are then measured on the full ensemble.

The remaining objectives are deterministic: \eqref{eq:cosh-profile} and \eqref{eq:cpn-smooth-profile} are minimized over the free sites by L-BFGS-B~\cite{Byrd:1995lbfgsb}, while the Dirichlet energy \eqref{eq:dirichlet-profile} is solved exactly as the sparse linear system \eqref{eq:lattice-laplace}. All of these objectives determine the normalized profile of the deformation in Step~1.
Step~2 is a separate minimization in the single variable $\alpha$: the full variance is swept over a coarse grid of amplitudes, then the best interval is used as a bracket within which a few steps of iterative Brent optimization is applied.

Figure~\ref{fig:training} illustrates the two-stage procedure of Section~\ref{sec:optimization} for Approximation~\ref{approx:weak-correlation}, applied to the $XY$ one-point function at $\beta=0.65$.
The normalized profile reaches a variance ratio of $0.21$ under the first stage of optimization. Freezing that shape and optimizing its scale against the full variance gives $\alpha_\star=1.86$ and a ratio of $0.13$, close to the $0.126$ obtained by optimizing the full profile directly, with $F_0\simeq2.0$, in the same comparison.
While optimizing the normalized profile takes $\mathcal{O}(10^3)$ iterations, the amplitude is fixed by $\mathcal{O}(50)$ evaluations of the variance, so the expense of the construction lies almost entirely in the stage that the approximations of Section~\ref{sec:opf-optimization} replace.

\section{Locality constraint and the global orbit}
\label{app:locality}

Figure~\ref{fig:locality} is the $\mathbb{CP}^2$ counterpart of Figure~\ref{fig:xy-opf-locality}, referred to in Section~\ref{sec:one-point-masking}, here showing that the same masking is required to avoid global modes of the deformation for an operator with several color-valued components.
Without the mask, training again finds the nearly constant global deformation of \eqref{eq:global-orbit}, which suppresses the variance without bound but carries no local information.
With the mask, the field localizes at the source and the variance ratio saturates at $\simeq0.7$.
The saturation value is consistent with the modest reductions found for this operator throughout Section~\ref{sec:opf-optimization}, where the deformation suppresses the bilinear only algebraically.

\section{Testing the factorization of the variance}
\label{app:opf-scaling}
\enlargethispage{12pt}

Figure~\ref{fig:opf-scaling} compares measured variance ratios (filled markers) with factorized, saddle-point predictions (open markers) evaluated at the optimized source amplitude $F_0$ from either the direct minimization or Approximation~\ref{approx:smooth-field} deformation fields.
The predictions broadly track the measurements across couplings and dimensions, but deviate from the measured ratios where effects discarded by the approximation---correlations between the operator and penalty term and fluctuations beyond leading order---become appreciable.
The gap between predictions and measurements is most visible for the scalar theory and the three-dimensional $XY$ model.
For $XY$, the operator--penalty factorization itself is exact; its residual gap comes from the saddle-point treatment of the penalty term.

\section{Results at fixed physical radius}
\label{app:physical-radius}

\begin{figure}[t]
  \centering
  \includegraphics[width=\linewidth]{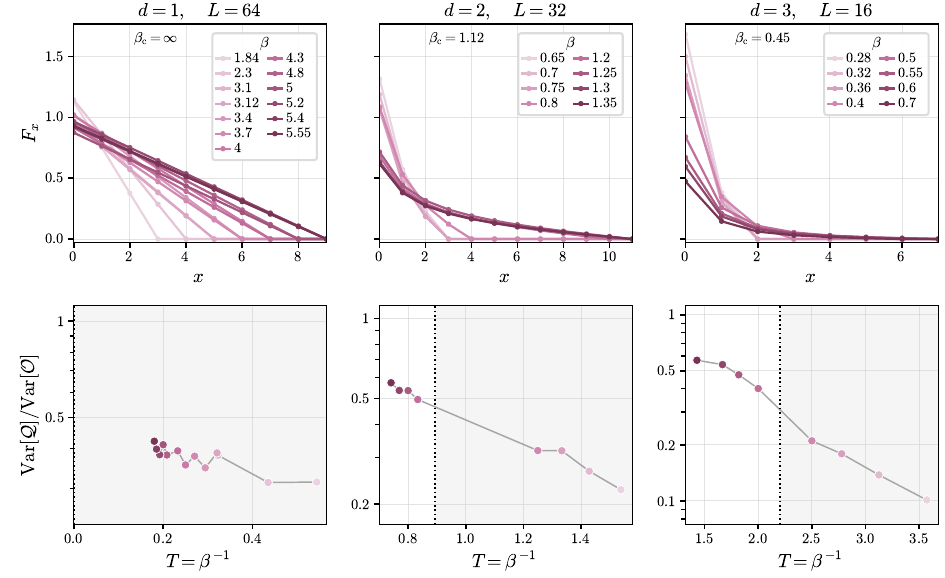}
  \caption{Fixed-physical-radius $XY$ scan with $R=\mathrm{round}(0.85\,\xi)$ using Approximation~\ref{approx:smooth-field}; columns show $d=1,2,3$.
  Top: optimized $F_x$ along the positive coordinate axis from the source (other coordinates zero), with curves colored by $\beta$.
  Each panel labels $\beta_{\rm c}$, which is infinite in $d=1$.
  Bottom: corresponding deformed-to-undeformed variance ratios versus $T=\beta^{-1}$; points match the profile colors, and vertical axes are logarithmic.}
  \label{fig:physical-radius-scaling}
\end{figure}

Section~\ref{sec:cl-scaling} predicts that in $d=1$ a mask of fixed physical size can retain its variance reduction towards the continuum limit.
Figure~\ref{fig:physical-radius-scaling} tests this in the $XY$ model using Approximation~\ref{approx:smooth-field}, with $R=\mathrm{round}(0.85\,\xi)$ at each coupling and $\xi$ the measured second-moment correlation length.

\begin{figure}[H]
  \centering
  \includegraphics[width=0.96\linewidth]{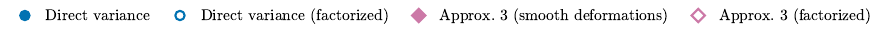}\par
  \vspace{0.05cm}
  \makebox[\linewidth][c]{\small\textbf{(a) complex scalar}}\par
  \vspace{0.08cm}
  \includegraphics[width=0.99\linewidth,height=0.269\linewidth]{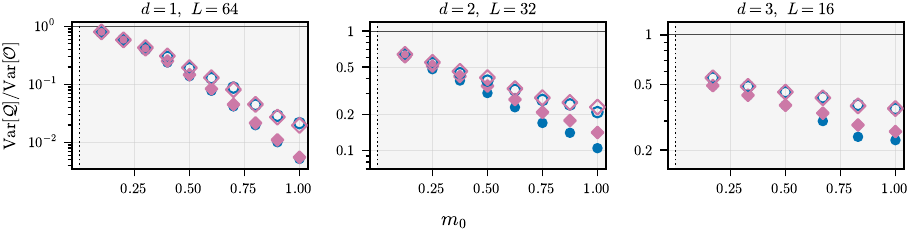}\par
  \vspace{0.02cm}
  \makebox[\linewidth][c]{\small\textbf{(b) $XY$ model}}\par
  \vspace{0.08cm}
  \includegraphics[width=0.99\linewidth,height=0.269\linewidth]{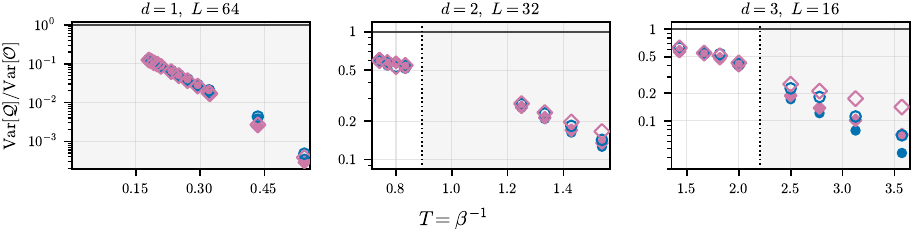}\par
  \vspace{0.02cm}
  \makebox[\linewidth][c]{\small\textbf{(c) $\mathbb{CP}^{2}$ model}}\par
  \vspace{0.08cm}
  \includegraphics[width=0.99\linewidth,height=0.269\linewidth]{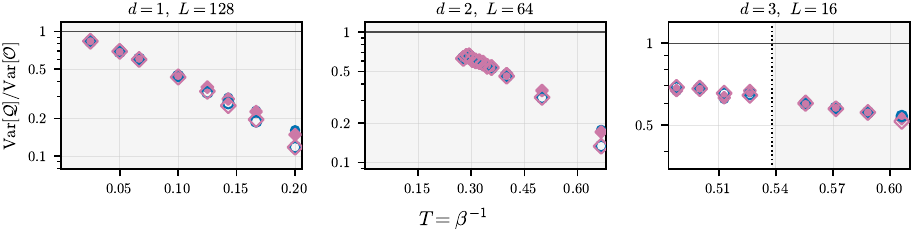}
  \caption{Masked one-point variance ratios for (a) $\phi_0$ in the complex scalar theory, (b) $e^{i\theta_0}$ in $XY$, and (c) $P_{01}(0)$ in the auxiliary-gauge $\mathbb{CP}^{2}$ model.
  Columns are $d=1,2,3$, the horizontal axis is $m_0$ in (a) and $T=\beta^{-1}$ in (b),(c), and vertical axes are logarithmic.
  Filled circles and diamonds show direct variance minimization and Approximation~\ref{approx:smooth-field}; the open markers show the factorized, saddle-point predictions using $F_0$ from each corresponding optimization: $e^{-F_0}$ where the deformation rescales the operator, as in (a),(b), and the algebraic response \eqref{eq:cpn-opf-deformation} for the bilinear of (c).
  Directly optimized deformation fields were optimized from a warm start given by Approximation~\ref{approx:smooth-field}.}
  \label{fig:opf-scaling}
\end{figure}

As $\xi$ grows, the deformation has more lattice sites over which to relax from the source to zero, while covering roughly the same physical distance.
In $d=1$, $\xi\sim\beta$ and $\mathrm{cap}(R)\sim1/R$, so the product $\beta\,\mathrm{cap}(R)$ in \eqref{eq:mask-optimum} stays nearly fixed.
The $d=1$ profiles spread over more sites, while the source amplitude and variance ratio level off towards low temperature.
At fixed $R$ the same ensembles lose orders of magnitude in improvement (Figure~\ref{fig:opf-scaling}b); scaling $R$ with $\xi$ instead retains a variance reduction by a factor of $\simeq2.5$--$3$, at a cost in deformed sites growing as $\xi^d$.

The $d=2,3$ scans do not show this stabilization: their variance ratios rise towards one at stronger coupling.
In $d=3$, enlarging $R$ cannot offset the penalty because $\mathrm{cap}(R)$ approaches a nonzero limit.
In $d=2$, it falls only as $1/\ln R$, so keeping the penalty scale fixed would require $R$ to grow exponentially with $\beta$, beyond the radii accessible here.
\clearpage

\clearpage
\bibliographystyle{JHEP}
\bibliography{main.bib}

\end{document}